\documentclass[11pt,draftclsnofoot,onecolumn]{IEEEtran}

\usepackage{amsmath,amsfonts,amssymb,amsthm}
\usepackage{mathrsfs}
\usepackage{comment,blkarray}
\usepackage{multirow,bigdelim}
\usepackage{mathrsfs}
\usepackage{cite}
\usepackage[ruled,commentsnumbered, vlined]{algorithm2e}
\usepackage{tikz}
\usepackage{verbatim}
\usepackage{graphicx}
\usepackage{subfigure}		
\usepackage{booktabs}	
\usepackage{xcolor}
\usepackage{colortbl}	

\usetikzlibrary{calc,fit,backgrounds}

\includecomment{itwfull}
\excludecomment{removeEX4}
\excludecomment{itw2016}
\excludecomment{journalonly}

\usepackage{url}
\usepackage{subfigure}
\usepackage{multicol}

\usepackage{ifpdf}															%
\ifpdf																		%
	\usepackage{hyperref}
\else																		%
\fi	
\usetikzlibrary{arrows,decorations.pathmorphing,decorations.footprints,fadings,calc,
trees,mindmap,shadows,decorations.text,patterns,positioning,shapes,matrix,fit}

\makeatletter

\newcommand{\Rmnum}[1]{\expandafter\@slowromancap\romannumeral #1@}

\newif\if@borderstar
\def\bordermatrix{\@ifnextchar*{%
  \@borderstartrue\@bordermatrix@i}{\@borderstarfalse\@bordermatrix@i*}%
}
\def\@bordermatrix@i*{\@ifnextchar[{\@bordermatrix@ii}{\@bordermatrix@ii[()]}}
\def\@bordermatrix@ii[#1]#2{%
\begingroup
  \m@th\@tempdima8.75\p@\setbox\z@\vbox{%
    \def\cr{\crcr\noalign{\kern 2\p@\global\let\cr\endline }}%
    \ialign {$##$\hfil\kern 2\p@\kern\@tempdima & \thinspace %
    \hfil $##$\hfil && \quad\hfil $##$\hfil\crcr\omit\strut %
    \hfil\crcr\noalign{\kern -\baselineskip}#2\crcr\omit %
    \strut\cr}}%
  \setbox\tw@\vbox{\unvcopy\z@\global\setbox\@ne\lastbox}%
  \setbox\tw@\hbox{\unhbox\@ne\unskip\global\setbox\@ne\lastbox}%
  \setbox\tw@\hbox{%
    $\kern\wd\@ne\kern -\@tempdima\left\@firstoftwo#1%
    \if@borderstar\kern2pt\else\kern -\wd\@ne\fi%
    \global\setbox\@ne\vbox{\box\@ne\if@borderstar\else\kern 2\p@\fi}%
    \vcenter{\if@borderstar\else\kern -\ht\@ne\fi%
    \unvbox\z@\kern -\if@borderstar2\fi\baselineskip}%
    \if@borderstar\kern -2\@tempdima\kern2\p@\else\,\fi\right\@secondoftwo#1 $%
  }\null \;\vbox{\kern\ht\@ne\box\tw@}%
\endgroup
}
\makeatother

\newtheorem{theorem}{Theorem}
\newtheorem{lemma}{Lemma}
\newtheorem{cor}{Corollary}

\newtheorem{remark}{Remark}
\allowdisplaybreaks

\newcommand{\mbC}{\mathbf{C}}

\def\Im{\mathrm{Im}}

\tikzstyle{vertex}=[draw,circle,fill=gray!30,minimum size=6pt, inner sep=0pt]

\newcommand{\Enone}{\bf{En1}}
\newcommand{\Entwo}{\bf{En2}}
\newcommand{\De}{\bf{De}}

\tikzstyle{block} = [draw, fill=blue!30, rectangle,
    minimum height=2em, minimum width=3em]
\tikzstyle{sum} = [draw, fill=blue!20, circle, node distance=1cm]
\tikzstyle{input} = [coordinate]
\tikzstyle{output} = [coordinate]
\tikzstyle{pinstyle} = [pin edge={to-,thin,black}]

\excludecomment{fullversion}

\begin{document}

\title{Asymmetric Zero-Error Distributed Function Compression: A Set-Theoretic Approach}

\author{Ruze~Zhang,~Jihang~Yang,~and~Xuan~Guang
\thanks{The authors are with the School of Mathematical
Sciences and the Key Laboratory of Pure Mathematics and
Combinatorics (LPMC), Nankai University, Tianjin 300071,
China (e-mails: rzzhang@nankai.edu.cn,
jihangyang@mail.nankai.edu.cn, xguang@nankai.edu.cn).}
}

\maketitle

\begin{abstract}
In this paper, we develop a set-theoretic approach to the problem
of asymmetric zero-error distributed function compression.
In this model, the encoder $\Enone$ can observe two correlated
information sources~$X$ and $Y$, whereas the encoder $\Entwo$
can observe only $Y$; and the decoder, which receives the
outputs of both the encoders, is required to compute with zero
error a function~$f$ of $X$ and $Y$.
We are interested in the single-letter characterization of the
rate region for arbitrary information sources with finite
alphabets and an arbitrary target function.
To this end, we consider the covering and partitioning
problems for set families.
We introduce the notions of the $\alpha$-covering number
and the $t$-partition number of a set family.
By proving the multiplicative property of the
$\alpha$-covering number, we obtain an asymptotic
characterization of the $t$-partition number of the
Cartesian powers of a set family. We further establish a relation between the
function-compression problem and the partitioning
problem for set families.
With this relation and the results on the partitioning problem,
we completely characterize the rate region in
single-letter form in terms of the $\alpha$-covering
numbers of a set family induced by the model.
\end{abstract}

 
\section{Introduction}

\begin{figure}[t]
\centering
\begin{tikzpicture}[auto,node distance=2cm,>=latex',thick]
\node [input,name=inputX,label=left:$X$] at (2.5,0) {};
\node [input,name=inputY,label=left:$Y$] at (2.5,-2.4) {};
\node [block] (en1) at (5.5,0) {{\bf En1}};
\node [block] (en2) at (5.5,-2.4) {{\bf En2}};
\node [block] (de) at (9,-1.2) {{\bf De}};
\node [output,name=output,label=above:\text{$f(X,Y)$}] at (11.5,-1.2) {};
\draw [->] (inputX) -- (en1);
\draw [->] (inputY) -- (en2); 
\draw [->] (inputY) -- (en1); 
\draw [->] (en1) -- node[above right] {$R_1$} (de);
\draw [->] (en2) -- node[below right] {$R_2$} (de);
\draw [->] (de) -- (output);
\end{tikzpicture}
\caption{The model $(X,Y;f)$ of asymmetric zero-error distributed function compression.}\label{fig:System_use}
\end{figure}
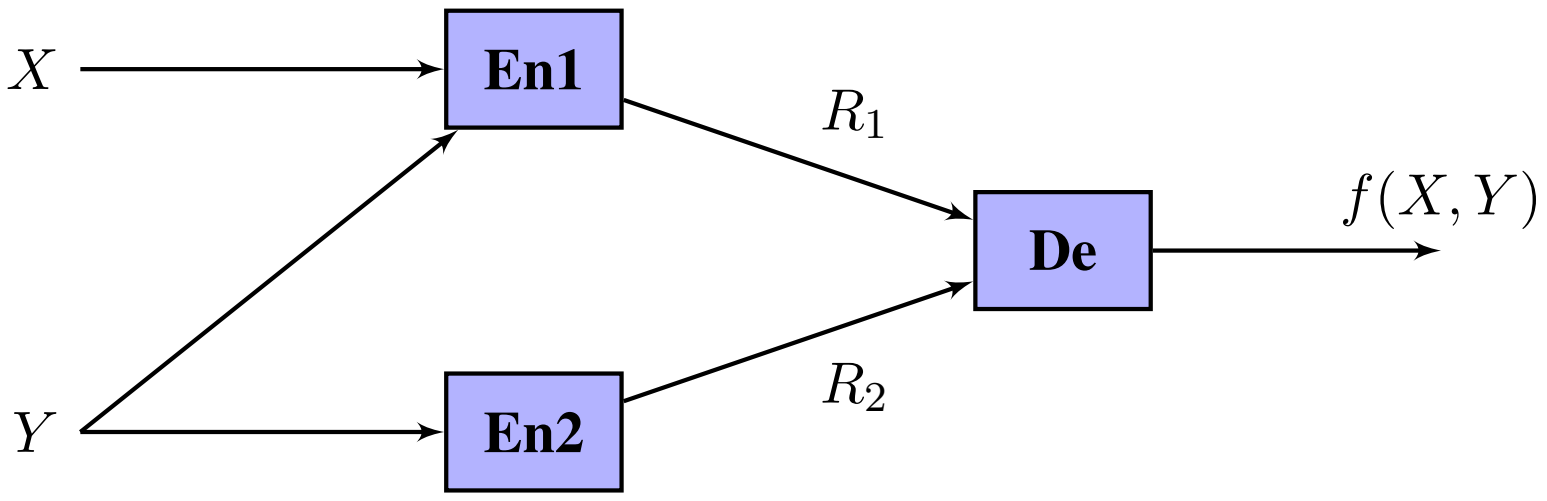

In this paper, we consider the problem of
\emph{asymmetric zero-error distributed function compression},
as depicted in Fig.\,\ref{fig:System_use}.
In this model, the encoder $\Enone$ can observe two correlated
information sources $X$ and $Y$, whereas the encoder $\Entwo$
can observe only $Y$; and the decoder $\De$, which receives the
outputs of both the encoders, is required to compute with zero
error a function~$f$ of $X$ and $Y$.
We use $(X,Y;f)$ to denote this model.
From the information-theoretic point of view, we are
interested in characterizing the \emph{(achievable) rate region}
for the model $(X,Y;f)$, which measures the efficiency
of computing the target function $f$.

In particular, when $X$ and $Y$ are two binary information
sources such that every pair of binary symbols can occur
with positive probability, and the target function $f$
is the binary arithmetic sum $X+Y$, the model $(X,Y;f)$
reduces to the asymmetric case of the model considered
in~\cite{Guang_Zero-Fun-Compre}.
As such, our model $(X,Y;f)$ can be regarded as
a generalization of the asymmetric case of the model
in~\cite{Guang_Zero-Fun-Compre} by considering arbitrary
correlated information sources and an arbitrary
target function.

\subsection{Related Works}

The line of research on data compression can be traced
back to Shannon's source coding theorem in his celebrated
work~\cite{Shannon-1948}, in which the compression of a
source over a point-to-point channel was discussed.
Multi-terminal source coding was launched by Slepian
and Wolf~\cite{Slepian-Wolf-IT73}, where two correlated
sources are compressed separately by two encoders;
and the decoder, which receives the outputs of both
encoders, is required to reconstruct the two sources
almost perfectly.
Ahlswede and K\"{o}rner~\cite{Ahlswede-Korner-IT75}
and Wyner~\cite{Wyner-IT75} considered the source coding
problem with a helper, where only one of the two
correlated sources is required to be reconstructed
at the decoder.

The problem of function compression with asymptotically
zero error has been investigated in the literature, e.g.,
\cite{Korner-Marton-IT73,
Orlitsky-Roche_general_side_inf_model_rat_reg,
Doshi_fun_comp_graph_color_sch,
Sefidgaran-Tchamkerten-ISIT12,
Feizi-Medard-IT14}.
Building on the Slepian-Wolf model, K\"{o}rner and
Marton~\cite{Korner-Marton-IT73} investigated the
computation of the modulo $2$ sum of two correlated
binary sources.
Doshi \textit{et al}.~\cite{Doshi_fun_comp_graph_color_sch}
generalized the K\"{o}rner-Marton model by requiring
the decoder to compute with asymptotically zero
error an arbitrary function of two correlated sources.
Feizi and M\'{e}dard~\cite{Feizi-Medard-IT14} further
investigated function compression over a tree network.
Orlitsky and Roche~\cite{Orlitsky-Roche_general_side_inf_model_rat_reg}
considered the function compression problem with side
information at the decoder, where the encoder compresses
a source $X$; and the decoder, which not only receives
the output of the encoder but also observes another
source $Y$ correlated with $X$, is required to compute
an arbitrary function of $X$ and $Y$ with asymptotically
zero error.

In the above-mentioned models, the sources and functions
are required to be compressed with asymptotically zero
error.
Another type of compression models is to consider
compressing with zero error the sources and functions.
Witsenhausen~\cite{Witsenhausen-IT-76} considered the
source coding problem with side information at the
decoder, where the encoder compresses a source $X$;
and the decoder, which not only receives the output
of the encoder but also observes another source $Y$
correlated with $X$, is required to reconstruct $X$
with zero error.
Subsequently, the zero-error compression problem building
on the Witsenhausen model was developed by Alon and
Orlitsky~\cite{Alon-Orlitsky_source_cod_graph_entropies},
where a variable-length code of the source $X$ was
considered.
Koulgi \textit{et al}.~\cite{Koulgi_zero-error-cod_cor_inf_sour}
considered a zero-error version of the Slepian-Wolf
model. Guang and Zhang~\cite{Guang_Zero-Fun-Compre}
investigated the zero-error distributed compression
problem of the binary arithmetic sum $X+Y$ for different
cases of the information sources available at the
two encoders.
In particular, for a typical asymmetric case where
one encoder observes the two sources $X$ and $Y$
and the other encoder only observes $Y$, the authors
characterized the compression capacity by developing
a novel graph coloring approach.

 Another related line of research is zero-error network
function computation, e.g.,
\cite{AppuswamyEtAl-IT11,
Kowshik-Kumar-IT12,
AppuswamyEtAl-IT13,
Ramamoorthy-Langberg-JSAC13,
Appuswamy-Franceschetti-IT14,
HuangEtAl-IT18,
GuangEtAl-IT19,
ZhangEtAl-JSAIT24,
Guang_UD-C-zero-error-ntf},
where in a directed acyclic network, a sink
node is required to compute with zero error a function
of the source messages generated at multiple source nodes.

 \subsection{Contributions and Organization of the Paper}

The main contributions and organization of the paper
are given as follows.
\begin{itemize}

\item In Section~\ref{sec:dis-fun-model}, we formally
present the model $(X,Y;f)$ of asymmetric zero-error
distributed function compression, and define the
function-compression codes and the rate region for
the model.

\item  In Section~\ref{sec:set-families}, we consider
two related problems for set families, namely, the
covering problem and the partitioning problem.
Several related covering and partitioning problems
have been studied in the literature, e.g.,
\cite{Lovasz-DM75,Scheinerman-Ullman-97,
Svitkina-Fleischer-SICOMP11,AlistarhEtAl-NIPS15}.
However, to the best of our knowledge, no general
asymptotic characterization of the $t$-partition number
of the Cartesian powers of a set family has been
obtained in the literature.
Toward this end, we introduce the notion of the
$\alpha$-covering number of a set family and prove
its multiplicative property with respect to the
Cartesian product of set families.
With this property, we obtain an asymptotic
characterization of the $t$-partition number of the
Cartesian powers of a set family in terms of the
$\alpha$-covering numbers of the set family.

\item In Section~\ref{sec:rate-region}, we first
establish a relation between the function-compression
problem for the model $(X,Y;f)$ and the partitioning
problem for a set family induced by the model.
With this relation and the results on the partitioning
problem obtained in Section~\ref{sec:set-families},
we completely characterize the rate region
$\mathcal R(X,Y;f)$ in single-letter form.

\end{itemize}

\section{Problem Formulation}\label{sec:dis-fun-model}

In this paper, we consider the model of \emph{asymmetric zero-error distributed function compression} for two correlated information sources as depicted in Fig.\,\ref{fig:System_use}. 
In this model, the encoder $\Enone$ can observe both information sources $X$ and $Y$, whereas the encoder $\Entwo$ can observe only $Y$; and the decoder $\De$, which receives the outputs of both encoders, is required to compute with zero error a function $f$ of $X$ and $Y$.
To be specific, we let the information sources $X$ and $Y$ be two arbitrary discrete random variables taking values in finite sets $\mathcal X$ and $\mathcal Y$, respectively, according to a joint probability distribution~$p$. We assume without loss of generality that the support sets of $X$ and $Y$ are $\mathcal X$ and $\mathcal Y$, respectively. We further denote by $\mathcal S_{XY}$ the support set of the pair $(X,Y)$, i.e.,
\begin{align*}
\mathcal S_{XY}=\big\{(x,y)\in\mathcal X\times\mathcal Y:~p(x,y)>0\big\}. 
\end{align*}
Further, we let
  $f\colon\mathcal X\times\mathcal Y\rightarrow\Im\,f$ be
 an arbitrary function  to be computed at the decoder $\De$, called 
 the \emph{target function}.\footnote{In this paper, we use $\Im\,f$ to stand for the image set of a function $f$.} We have thus specified our model and denote it by $(X,Y;f)$.

Now, we define a \emph{$k$-shot (function-compression) code} for the model $(X,Y;f)$ by which the target function $f$ can be computed $k$ times with zero error. Here, $k$ is a positive integer. Before giving the definition, we present some notation first. Let
\begin{align*}
\boldsymbol X\triangleq(X_1,X_2,\cdots,X_k) 
\quad\text{ and }\quad
\boldsymbol Y\triangleq(Y_1,Y_2,\cdots,Y_k) 
\end{align*}
be two length-$k$ random vectors, where
$(X_i,Y_i)$, $i=1,2,\cdots,k$, are independent and
identically distributed (i.i.d.) random pairs with
generic random pair $(X,Y)$.
Clearly, the support set of $(\boldsymbol X,\boldsymbol Y)$ is the
Cartesian power $\mathcal S_{XY}^{\,k}$.  Let
\begin{align*}
\boldsymbol x=(x_1,x_2,\cdots,x_k) 
\quad\text{ and }\quad
\boldsymbol y=(y_1,y_2,\cdots,y_k) 
\end{align*}
be two outputs of $\boldsymbol X$ and $\boldsymbol Y$, respectively, called the \emph{source messages}. We further let
\begin{align*}
f(\boldsymbol x,\boldsymbol y)
\triangleq\big(f(x_1,y_1),f(x_2,y_2),\cdots,f(x_k,y_k)\big) .
\end{align*}

A \emph{$k$-shot (function-compression) code} $\mbC$ for the model $(X,Y;f)$ consists of
\begin{itemize}
\item two \emph{encoding functions} $\phi_1$ and $\phi_2$ at the encoders $\Enone$ and $\Entwo$, respectively, where
\begin{align}
\left\{
\begin{array}{ll}
\phi_1:~\mathcal S_{XY}^{\,k}\longrightarrow\Im\,\phi_1,\\[2mm]
\phi_2:~\mathcal Y^k\longrightarrow\Im\,\phi_2;
\end{array}
\right.\label{eq:encoding-functions}
\end{align}
\item a \emph{decoding function} at the decoder $\De$
\begin{align*}
\psi:~\Im\,\phi_1\times\Im\,\phi_2\longrightarrow(\Im\,f)^k,
\end{align*}
which is used to compute the $k$ function values $f(\boldsymbol X,\boldsymbol Y)$.
\end{itemize}
We write this code as $\mbC=\{\phi_1,\phi_2;~\psi\}$, and it is called \emph{admissible} if
\begin{align}
\psi\big(\phi_1(\boldsymbol x,\boldsymbol y),\phi_2(\boldsymbol y)\big)
=f(\boldsymbol x,\boldsymbol y),
\qquad \forall~(\boldsymbol x,\boldsymbol y)\in\mathcal S_{XY}^{\,k}.
\label{eq:admissibility}
\end{align} 
The \emph{coding rates} at the encoders $\Enone$ and $\Entwo$ for such an admissible $k$-shot code $\mbC$ are defined by
\begin{align}
R_1(\mbC)=\frac{\log|\Im\,\phi_1|}{k}
\quad\text{ and }\quad
R_2(\mbC)=\frac{\log|\Im\,\phi_2|}{k},\label{def:compr-pair-R_1-R_2}\footnotemark
\end{align}
\footnotetext{In this paper, we always use ``$\log$'' to denote ``$\log_2$'', the logarithm with base $2$, for notational simplicity.}\noindent
 which are   the average number of bits transmitted from $\Enone$ to  $\De$ and the average number of bits transmitted  from $\Entwo$ to  $\De$  for computing with zero error  $f$ once by using the code $\mbC$.

Furthermore, we say that a pair $(R_1,R_2)$ of nonnegative real numbers  is {\em (asymptotically) achievable}  for the model $(X,Y;  f)$  if for any $\epsilon > 0$, there exists a positive integer $k$ and an admissible $k$-shot code~$\mbC$ such that
$$ R_1(\mbC) < R_1+\epsilon\quad\text{ and }\quad R_2(\mbC) < R_2+\epsilon.$$
 Consequently, the {\em (achievable) rate region}  for the model $(X,Y;  f)$ is defined by
\begin{equation*}\label{defi_compre-capacity}
\mathcal{R}(X,Y; f)\triangleq \Big\{\text{all achievable pairs $(R_1,R_2)$ for the model $(X,Y;  f)$}\Big\}.
\end{equation*}
Clearly, the rate region is closed and convex. 

\section{Covering and Partitioning Problems for Set Families}\label{sec:set-families}

In this section, we consider the covering and
partitioning problems for set families.
Briefly speaking, we introduce the notions of the
$\alpha$-covering number and the $t$-partition number
of a set family.
By proving the multiplicative property of the
$\alpha$-covering number, we obtain lower and upper
bounds on the $t$-partition number of the Cartesian
powers of a set family in terms of its
$\alpha$-covering numbers.

\subsection{The Covering Problem}

In this subsection, we introduce the notion of the
$\alpha$-covering number of a set family and prove
several properties of the $\alpha$-covering number.
In particular, we prove that the $\alpha$-covering
number is multiplicative with respect to the
Cartesian product of set families.

Let $\mathcal A=\{A_1,A_2,\cdots,A_m\}$
be an arbitrary family of $m$ nonempty finite sets,
where $m$ is a positive integer.\footnote{In this paper, unless otherwise specified, we assume
that a set family consists of $m$ nonempty finite sets
for some positive integer $m$.}
For any real number $\alpha\geq1$, we define
the \emph{$\alpha$-covering number}
of $\mathcal A$, denoted by $\Gamma_\alpha(\mathcal A)$,
as the optimal value of the following linear program:
\begin{align}
\Gamma_\alpha(\mathcal A)
=&\min_{\lambda_{\mathcal P}\geq0,\;\forall\;
 \mathcal P\subseteq\mathcal A}
~~\sum_{ \mathcal P\subseteq\mathcal A}
\lambda_{\mathcal P}\cdot
\bigg|\bigcup_{A\in\mathcal P}
A\;\bigg|^\alpha
\label{eq:fractional-cover}\\[4mm]
\textup{s.t.}\quad&
\sum_{\textup{all}\;\mathcal P\subseteq\mathcal A
\;\textup{s.t.}\;A\in\mathcal P}
\lambda_{\mathcal P}\geq1,
\qquad\forall~A\in\mathcal A.\notag
\end{align}

\begin{remark}\label{rem:gamma-alpha-upper-bound}
For any family $\mathcal A$ of nonempty finite sets
and any real number $\alpha\geq1$, we have
\begin{align}
\Gamma_\alpha(\mathcal A)
\leq\bigg|\bigcup_{A\in\mathcal A}A\;\bigg|^\alpha.
\label{eq:gamma-alpha-upper-bound}
\end{align}
To see this, we construct a feasible solution
$(\lambda_{\mathcal P}:\;\mathcal P\subseteq\mathcal A)$
to the linear program in \eqref{eq:fractional-cover}, where
\begin{align*}
\lambda_{\mathcal P}=
\begin{cases}
\;1&\quad\textup{if}~\mathcal P=\mathcal A,\\
\;0&\quad\textup{otherwise}.
\end{cases}
\end{align*}
We readily see that
\begin{align*}
\sum_{\textup{all}\;\mathcal P\subseteq\mathcal A
\;\textup{s.t.}\;A\in\mathcal P}
\lambda_{\mathcal P}
=\lambda_{\mathcal A}=1,
\qquad\forall~A\in\mathcal A,
\end{align*}
which implies   the feasibility of
$(\lambda_{\mathcal P}:\;\mathcal P\subseteq\mathcal A)$.
Thus, by \eqref{eq:fractional-cover}, we have
\begin{align*}
\Gamma_\alpha(\mathcal A)
\leq\sum_{\mathcal P\subseteq\mathcal A}
\lambda_{\mathcal P}\cdot
\bigg|\bigcup_{A\in\mathcal P}A\;\bigg|^\alpha=\bigg|\bigcup_{A\in\mathcal A}A\;\bigg|^\alpha.
\end{align*} 
\end{remark}

We   present some basic properties of
$\Gamma_\alpha(\mathcal A)$ in the following three lemmas.

\begin{lemma}\label{lem:gamma1-properties}
For any family $\mathcal A$ of nonempty finite sets,
\begin{align*}
\Gamma_1(\mathcal A)=
\bigg|\bigcup_{A\in\mathcal{A}}
\,A \bigg|.
\end{align*}
\end{lemma}

\begin{IEEEproof}
By \eqref{eq:gamma-alpha-upper-bound} in Remark~\ref{rem:gamma-alpha-upper-bound},
we first have
$\Gamma_1(\mathcal A)\leq
\big|\bigcup_{A\in\mathcal{A}}A\big|$. 
To complete the proof,
it suffices to prove that
$$\Gamma_1(\mathcal A)\geq
\bigg|\bigcup_{A\in\mathcal A}A\,\bigg|.$$
Let $(\lambda_{\mathcal P}^*:\;
\mathcal P\subseteq\mathcal A)$
be an optimal solution to the linear program
for $\Gamma_1(\mathcal A)$
(cf.~\eqref{eq:fractional-cover} with $\alpha=1$). Then, we have 
$\lambda_{\mathcal P}^*\geq0$ for all
$ \mathcal P\subseteq\mathcal A$,
\begin{align}
\sum_{\textup{all}\;\mathcal P\subseteq\mathcal A
\;\textup{s.t.}\;A\in\mathcal P}
\lambda_{\mathcal P}^*\geq1,
\qquad\forall~A\in\mathcal A,
\label{Gamma1-cond2}
\end{align}
and
\begin{align}
\Gamma_1(\mathcal A)=
\sum_{\mathcal P\subseteq\mathcal A}
\lambda_{\mathcal P}^*\cdot
\bigg|\bigcup_{A\in\mathcal P}
A\;\bigg|.
\label{Gamma1-cond1}
\end{align}
By \eqref{Gamma1-cond1}, we further have
\begin{align}
\Gamma_1(\mathcal A)
&=\sum_{ \mathcal P\subseteq\mathcal A}~
\sum_{a\in\bigcup_{A\in\mathcal P}A}
\lambda_{\mathcal P}^* =\sum_{a\in\bigcup_{A\in\mathcal A}A}~
\sum_{\textup{all}\;\mathcal P\subseteq\mathcal A
\;\textup{s.t.}\;
a\in\bigcup_{A\in\mathcal P}A}
\lambda_{\mathcal P}^*,
\label{eq:gamma-one-sum}
\end{align}
where the second equality follows by interchanging
the order of the two summations in view of the fact that
$\bigcup_{A\in\mathcal P}A
\subseteq\bigcup_{A\in\mathcal A}A$
for all $\mathcal P\subseteq\mathcal A$.

In the following, for an arbitrary
$a\in\bigcup_{A\in\mathcal A}A$,
we consider
\begin{align}
\sum_{\textup{all}\;\mathcal P\subseteq\mathcal A
\;\textup{s.t.}\;
a\in\bigcup_{A\in\mathcal P}A}
\lambda_{\mathcal P}^*
\geq
\sum_{\textup{all}\;\mathcal P\subseteq\mathcal A
\;\textup{s.t.}\;A_0\in\mathcal P}
\lambda_{\mathcal P}^*
\geq1,
\label{eq:gamma-one-z}
\end{align}
where $A_0$ is a fixed set in $\mathcal A$
such that $a\in A_0$;
the first inequality follows from  $\lambda_{\mathcal P}^*\geq 0$ for all
$\mathcal P\subseteq\mathcal A$ and the fact that
$a\in\bigcup_{A\in\mathcal P}A$
whenever $A_0\in\mathcal P$;
and the second inequality follows from
\eqref{Gamma1-cond2}.

Since \eqref{eq:gamma-one-z} holds for all
$a\in\bigcup_{A\in\mathcal A}A$, by
\eqref{eq:gamma-one-sum}, we obtain that
\begin{align*}
\Gamma_1(\mathcal A)
\geq
\sum_{a\in\bigcup_{A\in\mathcal A}A}1
=\bigg|\bigcup_{A\in\mathcal A}
A\;\bigg|.
\end{align*}
The lemma is proved.
\end{IEEEproof}

\begin{lemma}\label{lem:gamma-infnity-properties}
For any family $\mathcal A$ of nonempty finite sets,
\begin{align*}
\lim_{\alpha\rightarrow+\infty}
\frac{\log\Gamma_\alpha(\mathcal A)}{\alpha}
=\max_{A\in\mathcal A}\log|A|.
\end{align*}
\end{lemma}

\begin{IEEEproof}
Consider an arbitrary real number $\alpha\geq1$.
We first prove an upper bound on $\Gamma_\alpha(\mathcal A)$.
Towards this end, we construct a feasible solution
$(\lambda_{\mathcal P}:\;\mathcal P\subseteq\mathcal A)$
to the linear program for $\Gamma_\alpha(\mathcal A)$
(cf.~\eqref{eq:fractional-cover}), where
\begin{align}
\lambda_{\mathcal P}=
\begin{cases}
\;1&\quad\text{if~}|\mathcal P|=1,\\
\;0&\quad\text{otherwise}.
\end{cases}\label{speci-lamda}
\end{align}
For each $A\in\mathcal A$, by \eqref{speci-lamda} we have
\begin{align*}
\sum_{\textup{all}\;\mathcal P\subseteq\mathcal A
\;\textup{s.t.}\;A\in\mathcal P}
\lambda_{\mathcal P}=\lambda_{\{A\}}=1,
\end{align*}
which implies the feasibility of
$(\lambda_{\mathcal P}:\;\mathcal P\subseteq\mathcal A)$.
It thus follows from \eqref{eq:fractional-cover} that
\begin{align}
\Gamma_\alpha(\mathcal A)
&\leq\sum_{\mathcal P\subseteq\mathcal A}
\lambda_{\mathcal P}\cdot
\bigg|\bigcup_{A\in\mathcal P}
A\;\bigg|^\alpha
=\sum_{A\in\mathcal A}|A|^\alpha
\leq|\mathcal A|\cdot
\max_{A\in\mathcal A}|A|^\alpha,
\label{eq:gamma-alpha-upper}
\end{align}
where the equality follows from \eqref{speci-lamda}.

We next prove a lower bound on $\Gamma_\alpha(\mathcal A)$.
Let $(\lambda_{\mathcal P}^*:\;\mathcal P\subseteq\mathcal A)$
be an optimal solution to the linear program
for $\Gamma_\alpha(\mathcal A)$
(cf.~\eqref{eq:fractional-cover}). Then, we have   
$\lambda_{\mathcal P}^*\geq0$ for all
$\mathcal P\subseteq\mathcal A$,
\begin{align}
\sum_{\textup{all}\;\mathcal P\subseteq\mathcal A
\;\textup{s.t.}\;A\in\mathcal P}
\lambda_{\mathcal P}^*\geq1,
\qquad\forall~A\in\mathcal A,
\label{eq:gamma-alpha-cond1}
\end{align}
and
\begin{align}
\Gamma_\alpha(\mathcal A)=
\sum_{\mathcal P\subseteq\mathcal A}
\lambda_{\mathcal P}^*\cdot
\bigg|\bigcup_{A\in\mathcal P}
A\;\bigg|^\alpha.
\label{eq:gamma-alpha-cond2}
\end{align}

Consider an arbitrary but fixed  set $A\in\mathcal A$. By
\eqref{eq:gamma-alpha-cond2}, we have
\begin{align}
\Gamma_\alpha(\mathcal A)
&\geq
\sum_{\textup{all}\;\mathcal P\subseteq\mathcal A
\;\textup{s.t.}\;A\in\mathcal P}
\lambda_{\mathcal P}^*\cdot
\bigg|\bigcup_{B\in\mathcal P}
B\;\bigg|^\alpha
\nonumber\\
&\geq
\sum_{\textup{all}\;\mathcal P\subseteq\mathcal A
\;\textup{s.t.}\;A\in\mathcal P}
\lambda_{\mathcal P}^*\cdot|A|^\alpha
\nonumber\\
&=|A|^\alpha\cdot
\sum_{\textup{all}\;\mathcal P\subseteq\mathcal A
\;\textup{s.t.}\;A\in\mathcal P}
\lambda_{\mathcal P}^*,
\label{eq:gamma-alpha-lower1}
\end{align}
where the first inequality follows from
$\lambda_{\mathcal P}^*\geq0$ for all
$\mathcal P\subseteq\mathcal A$,
and the second inequality follows from the fact that
$A\subseteq\bigcup_{B\in\mathcal P}B$
whenever $A\in\mathcal P$.
With \eqref{eq:gamma-alpha-cond1}, we continue
to consider \eqref{eq:gamma-alpha-lower1}:
\begin{align}
\Gamma_\alpha(\mathcal A)
&\geq|A|^\alpha\cdot
\sum_{\textup{all}\;\mathcal P\subseteq\mathcal A
\;\textup{s.t.}\;A\in\mathcal P}
\lambda_{\mathcal P}^* \geq|A|^\alpha.
\label{eq:gamma-alpha-lower2}
\end{align}
Since \eqref{eq:gamma-alpha-lower2} holds for all
$A\in\mathcal A$, we obtain that
\begin{align}
\Gamma_\alpha(\mathcal A)\geq
\max_{A\in\mathcal A}|A|^\alpha.
\label{eq:gamma-alpha-lower}
\end{align}

Combining \eqref{eq:gamma-alpha-upper} and
\eqref{eq:gamma-alpha-lower}, we obtain that
\begin{align*}
\max_{A\in\mathcal A}|A|^\alpha
\leq\Gamma_\alpha(\mathcal A)
\leq|\mathcal A|\cdot
\max_{A\in\mathcal A}|A|^\alpha,
\end{align*} 
or equivalently,
\begin{align}
\max_{A\in\mathcal A}\log|A|
&\leq\frac{\log\Gamma_\alpha(\mathcal A)}{\alpha}
\leq\frac{\log|\mathcal A|}{\alpha}
+\max_{A\in\mathcal A}\log|A|.
\label{eq:gamma-alpha-log-bound}
\end{align}
Since $\lim_{\alpha\rightarrow+\infty}
\frac{\log|\mathcal A|}{\alpha}=0$, by
\eqref{eq:gamma-alpha-log-bound}, we readily see that
\begin{align*}
\lim_{\alpha\rightarrow+\infty}
\frac{\log\Gamma_\alpha(\mathcal A)}{\alpha}
=\max_{A\in\mathcal A}\log|A|.
\end{align*}
The lemma is proved.
\end{IEEEproof}

\begin{lemma}\label{lem:gamma-selection}
Let $\mathcal A$ be a family  of nonempty finite sets.
For any real number $\alpha\geq1$ and any probability
distribution $q$ on $\mathcal A$, there exists a
nonempty subfamily $\mathcal P$ of $\mathcal A$ such that
\begin{align*}
\sum_{A\in\mathcal P}q(A)
\geq\frac{\; |\bigcup_{A\in\mathcal P}A |^\alpha\;}
{\Gamma_\alpha(\mathcal A)}. 
\end{align*}
\end{lemma}

\begin{IEEEproof}
Consider an arbitrary real number $\alpha\geq1$
and an arbitrary probability distribution $q$
on $\mathcal A$.
We assume the contrary that
\begin{align}
\sum_{A\in\mathcal P}q(A)
<\frac{\;\big|\bigcup_{A\in\mathcal P}A\big|^\alpha\;}
{\Gamma_\alpha(\mathcal A)},
\qquad\forall~ \mathcal P\subseteq\mathcal A~\text{with}~\mathcal P\neq\emptyset.
\label{assump}
\end{align}

Let $(\lambda_{\mathcal P}^*:\;\mathcal P\subseteq\mathcal A)$
be an optimal solution to the linear program for
$\Gamma_\alpha(\mathcal A)$ (cf.~\eqref{eq:fractional-cover}),
which implies that $\lambda_{\mathcal P}^*\geq0$ for all
$\mathcal P\subseteq\mathcal A$,
\begin{align}
\sum_{\textup{all}\;\mathcal P\subseteq\mathcal A
\;\textup{s.t.}\;A\in\mathcal P}
\lambda_{\mathcal P}^*\geq1,
\qquad\forall~A\in\mathcal A,
\label{gamma-selection-cond1}
\end{align}
and
\begin{align}
\Gamma_\alpha(\mathcal A)=
\sum_{\mathcal P\subseteq\mathcal A}
\lambda_{\mathcal P}^*\cdot
\bigg|\bigcup_{A\in\mathcal P}
A\;\bigg|^\alpha.
\label{eq:gamma-optimal-value}
\end{align}
We note that  $\lambda_{\mathcal P}^*\geq0$ for all
$\mathcal P\subseteq\mathcal A$ and at least one
$\lambda_{\mathcal P}^*$ with $\mathcal P\ne\emptyset$
is positive
(cf.~\eqref{gamma-selection-cond1}).
Together with~\eqref{assump} and \eqref{eq:gamma-optimal-value}, we have
\begin{align}
\sum_{\mathcal P\subseteq\mathcal A}
\lambda_{\mathcal P}^*\bigg(\sum_{A\in\mathcal P}q(A)\bigg)
&<\frac{1}{\Gamma_\alpha(\mathcal A)}
\sum_{\mathcal P\subseteq\mathcal A}
\lambda_{\mathcal P}^*\cdot
\bigg|\bigcup_{A\in\mathcal P}
A\;\bigg|^\alpha
=1.
\label{eq:gamma-selection-contradiction}
\end{align} 

On the other hand, we consider
\begin{align}
\sum_{\mathcal P\subseteq\mathcal A}
\lambda_{\mathcal P}^*\bigg(\sum_{A\in\mathcal P}q(A)\bigg)
&=\sum_{A\in\mathcal A}q(A)\bigg(
\sum_{\textup{all}\;\mathcal P\subseteq\mathcal A
\;\textup{s.t.}\;A\in\mathcal P}\lambda_{\mathcal P}^*
\bigg)
\nonumber\\
&\geq\sum_{A\in\mathcal A}q(A)=1,
\label{eq:weighted-probability}
\end{align}
where the first equality follows by interchanging
the order of summation over $\mathcal P$ and $A$,
and the inequality follows from
\eqref{gamma-selection-cond1} and $q(A)\geq0$
for all $A\in\mathcal A$.
This contradicts \eqref{eq:gamma-selection-contradiction},
and hence the assumption \eqref{assump} is not true.
The lemma is thus proved.
\end{IEEEproof}

Let
$
\mathcal A=\{A_1,A_2,\cdots,A_m\}
$ and $
\mathcal B=\{B_1,B_2,\cdots,B_n\}
$
be any two families of nonempty finite sets,
where $m$ and $n$ are two positive integers.
We define the Cartesian product of $\mathcal A$
and $\mathcal B$, denoted by $\mathcal A\otimes\mathcal B$,
as
\begin{align*}
\mathcal A\otimes\mathcal B
\triangleq
\big\{  A_i\times B_j:~
1\leq i\leq m,\ 1\leq j\leq n\big\}.
\end{align*}
Since all the sets in $\mathcal A$ and $\mathcal B$
are nonempty, we readily see that
\begin{align*}
|\mathcal A\otimes\mathcal B|
=|\mathcal A|\cdot|\mathcal B|.
\end{align*}
Furthermore, for any positive integer $k$, we define
the $k$-th Cartesian power of $\mathcal{A}$ as
\begin{align*}
\mathcal A^{\otimes k}\triangleq
\underbrace{\mathcal A\otimes\mathcal A\otimes\cdots
\otimes\mathcal A}_{k}.
\end{align*} 
Clearly, we have $|\mathcal A^{\otimes k}|=|\mathcal A|^k$.

The following theorem establishes the multiplicative
property of the $\alpha$-covering number.

\begin{theorem}\label{lem:exact-tensorization}
Consider two finite families $\mathcal A$ and
$\mathcal B$ of nonempty finite sets. Then, 
\begin{align*}
\Gamma_\alpha(\mathcal A\otimes\mathcal B)
=\Gamma_\alpha(\mathcal A)\cdot\Gamma_\alpha(\mathcal B),\qquad\forall~\alpha\geq1.
\end{align*}
\end{theorem}

\begin{IEEEproof}
Consider an arbitrary real number $\alpha\geq1$.
We first prove that
$\Gamma_\alpha(\mathcal A\otimes\mathcal B)
\leq\Gamma_\alpha(\mathcal A)\cdot\Gamma_\alpha(\mathcal B)$.
Let $(\lambda_{\mathcal P}^{(1)}:\;\mathcal P\subseteq\mathcal A)$
be an optimal solution to the linear program for
$\Gamma_\alpha(\mathcal A)$ (cf.~\eqref{eq:fractional-cover}),
which implies that $\lambda_{\mathcal P}^{(1)}\geq0$ for all
$\mathcal P\subseteq\mathcal A$,
\begin{align}
\sum_{\textup{all}\;\mathcal P\subseteq\mathcal A
\;\textup{s.t.}\;A\in\mathcal P}
\lambda_{\mathcal P}^{(1)}\geq1,
\qquad\forall~A\in\mathcal A,
\label{eq:first-covering-constraint}
\end{align}
and
\begin{align}
\Gamma_\alpha(\mathcal A)=
\sum_{\mathcal P\subseteq\mathcal A}
\lambda_{\mathcal P}^{(1)}\cdot
\bigg|\bigcup_{A\in\mathcal P}A\;\bigg|^\alpha.
\label{eq:first-optimal-value}
\end{align}
Similarly, let
$(\lambda_{\mathcal Q}^{(2)}:\;\mathcal Q\subseteq\mathcal B)$
be an optimal solution to the linear program for
$\Gamma_\alpha(\mathcal B)$,
which implies that $\lambda_{\mathcal Q}^{(2)}\geq0$ for all
$\mathcal Q\subseteq\mathcal B$,
\begin{align}
\sum_{\textup{all}\;\mathcal Q\subseteq\mathcal B
\;\textup{s.t.}\;B\in\mathcal Q}
\lambda_{\mathcal Q}^{(2)}\geq1,
\qquad\forall~B\in\mathcal B,
\label{eq:second-covering-constraint}
\end{align}
and
\begin{align}
\Gamma_\alpha(\mathcal B)=
\sum_{\mathcal Q\subseteq\mathcal B}
\lambda_{\mathcal Q}^{(2)}\cdot
\Bigg|\bigcup_{B\in\mathcal Q}B\;\Bigg|^\alpha.
\label{eq:second-optimal-value}
\end{align}

With $(\lambda_{\mathcal P}^{(1)}:\;\mathcal P\subseteq\mathcal A)$ and $(\lambda_{\mathcal Q}^{(2)}:\;\mathcal Q\subseteq\mathcal B)$, we construct a feasible
solution $(\lambda_{\mathcal R}:\;
\mathcal R\subseteq\mathcal A\otimes\mathcal B)$
to the linear program for
$\Gamma_\alpha(\mathcal A\otimes\mathcal B)$, where
\begin{align}
\lambda_{\mathcal R}\triangleq
\begin{cases}
\lambda_{\mathcal P}^{(1)}\cdot\lambda_{\mathcal Q}^{(2)}
&\quad\textup{if }\mathcal R=\mathcal P\otimes\mathcal Q
~\textup{for some nonempty subfamilies}~
\mathcal P\subseteq\mathcal A
~\textup{and}~
\mathcal Q\subseteq\mathcal B,\\ 
0&\quad\textup{otherwise}.
\end{cases}
\label{eq:product-construction}
\end{align}
We now verify the feasibility of
$(\lambda_{\mathcal R}:\;
\mathcal R\subseteq\mathcal A\otimes\mathcal B)$.
Clearly, $\lambda_{\mathcal R}\geq0$ for all
$\mathcal R\subseteq\mathcal A\otimes\mathcal B$.
Further, for any $A\times B\in\mathcal A\otimes\mathcal B$,
where $A\in\mathcal A$ and $B\in\mathcal B$, we have
\begin{align}
&\sum_{\textup{all}\;\mathcal R\subseteq
\mathcal A\otimes\mathcal B
\;\textup{s.t.}\;A\times B\in\mathcal R}
\lambda_{\mathcal R}
=\bigg(
\sum_{\textup{all}\;\mathcal P\subseteq\mathcal A
\;\textup{s.t.}\;A\in\mathcal P}
\lambda_{\mathcal P}^{(1)}
\bigg)
\bigg(
\sum_{\textup{all}\;\mathcal Q\subseteq\mathcal B
\;\textup{s.t.}\;B\in\mathcal Q}
\lambda_{\mathcal Q}^{(2)}
\bigg)\geq1,
\label{eq:product-feasible-solution}
\end{align}
where the equality follows from
\eqref{eq:product-construction} and the inequality
follows from \eqref{eq:first-covering-constraint}
and \eqref{eq:second-covering-constraint}. 

Since $(\lambda_{\mathcal R}:\;
\mathcal R\subseteq\mathcal A\otimes\mathcal B)$
is a feasible solution to the linear program for
$\Gamma_\alpha(\mathcal A\otimes\mathcal B)$, we have
\begin{align}
\Gamma_\alpha(\mathcal A\otimes\mathcal B)
&\leq
\sum_{\mathcal R\subseteq\mathcal A\otimes\mathcal B}
\lambda_{\mathcal R}\cdot
\bigg|\bigcup_{A\times B\in\mathcal R}
(A\times B)\;\bigg|^\alpha
\nonumber\\
&=\sum_{\mathcal P\subseteq\mathcal A}~
\sum_{\mathcal Q\subseteq\mathcal B}
\lambda_{\mathcal P}^{(1)}\cdot
\lambda_{\mathcal Q}^{(2)}\cdot
\bigg|\bigcup_{A\times B\in\mathcal P\otimes\mathcal Q}
(A\times B)\;\bigg|^\alpha
\label{eq:product-upper-bound0}\\
&=\sum_{\mathcal P\subseteq\mathcal A}~
\sum_{\mathcal Q\subseteq\mathcal B}
\lambda_{\mathcal P}^{(1)}\cdot
\lambda_{\mathcal Q}^{(2)}\cdot
\bigg|\bigcup_{A\in\mathcal P}A\;\bigg|^\alpha
\cdot
\bigg|\bigcup_{B\in\mathcal Q}B\;\bigg|^\alpha
\nonumber\\
&=\bigg(
\sum_{\mathcal P\subseteq\mathcal A}
\lambda_{\mathcal P}^{(1)}\cdot
\bigg|\bigcup_{A\in\mathcal P}A\;\bigg|^\alpha
\bigg)
\bigg(
\sum_{\mathcal Q\subseteq\mathcal B}
\lambda_{\mathcal Q}^{(2)}\cdot
\bigg|\bigcup_{B\in\mathcal Q}B\;\bigg|^\alpha
\bigg)
\nonumber\\
&=\Gamma_\alpha(\mathcal A)\cdot\Gamma_\alpha(\mathcal B),
\label{eq:product-upper-bound}
\end{align}
where the equality~\eqref{eq:product-upper-bound0}
follows from \eqref{eq:product-construction},
and the equality~\eqref{eq:product-upper-bound}
follows from \eqref{eq:first-optimal-value}
and \eqref{eq:second-optimal-value}.
This proves
$\Gamma_\alpha(\mathcal A\otimes\mathcal B)
\leq\Gamma_\alpha(\mathcal A)\cdot\Gamma_\alpha(\mathcal B)$.

We next prove that
$\Gamma_\alpha(\mathcal A\otimes\mathcal B)
\geq\Gamma_\alpha(\mathcal A)\cdot\Gamma_\alpha(\mathcal B)$.
Since $\Gamma_\alpha(\mathcal A)$ is the optimal value of
a linear program (cf.~\eqref{eq:fractional-cover}),
by the duality theorem of linear programming, we have
\begin{align}
\Gamma_\alpha(\mathcal A)
=&\max_{w_A^{(1)}\geq0,\;\forall\;A\in\mathcal A}
~~\sum_{A\in\mathcal A}w_A^{(1)}
\label{eq:first-dual}\\[4mm]
\textup{s.t.}\quad&
\sum_{A\in\mathcal P}w_A^{(1)}
\leq\bigg|\bigcup_{A\in\mathcal P}A\;\bigg|^\alpha,
\qquad\forall~\mathcal P\subseteq\mathcal A.\notag
\end{align}
Similarly, for $\Gamma_\alpha(\mathcal B)$, we have
\begin{align}
\Gamma_\alpha(\mathcal B)
=&\max_{w_B^{(2)}\geq0,\;\forall\;B\in\mathcal B}
~~\sum_{B\in\mathcal B}w_B^{(2)}
\label{eq:second-dual}\\[4mm]
\textup{s.t.}\quad&
\sum_{B\in\mathcal Q}w_B^{(2)}
\leq\bigg|\bigcup_{B\in\mathcal Q}B\;\bigg|^\alpha,
\qquad\forall~\mathcal Q\subseteq\mathcal B.\notag
\end{align}

Let $(w_A^{(1)}:\;A\in\mathcal A)$ and
$(w_B^{(2)}:\;B\in\mathcal B)$
be optimal solutions to the linear programs in
\eqref{eq:first-dual} and
\eqref{eq:second-dual}, respectively. We let
\begin{align}
w_{A\times B} \triangleq w_A^{(1)} w_B^{(2)},\qquad\forall~A\in\mathcal A,~B\in\mathcal B.
\label{eq:product-dual-variable}
\end{align}
We claim that
$(w_{A\times B}:\;A\in\mathcal A,B\in\mathcal B)$
is a feasible solution to the dual problem of the linear
program for $\Gamma_\alpha(\mathcal A\otimes\mathcal B)$, i.e.,
\begin{align}
\sum_{A\times B\in\mathcal R}w_{A\times B}
\leq\bigg|\bigcup_{A\times B\in\mathcal R}
(A\times B)\;\bigg|^\alpha,
\qquad\forall~\mathcal R\subseteq\mathcal A\otimes\mathcal B.
\label{eq:product-weight-bound}
\end{align}
With this, we obtain that
\begin{align}
\Gamma_\alpha(\mathcal A\otimes\mathcal B)
\geq
\sum_{A\times B\in\mathcal A\otimes\mathcal B}w_{A\times B}
=\bigg(\sum_{A\in\mathcal A}w_A^{(1)}\bigg)
\bigg(\sum_{B\in\mathcal B}w_B^{(2)}\bigg)
=\Gamma_\alpha(\mathcal A)\cdot\Gamma_\alpha(\mathcal B),
\label{eq:product-lower-bound}
\end{align}
where the first equality in \eqref{eq:product-lower-bound}
follows from \eqref{eq:product-dual-variable},
and the last equality in \eqref{eq:product-lower-bound}
follows from the fact that $\big(w_A^{(1)}:\;A\in\mathcal A\big)$ and
$\big(w_B^{(2)}:\;B\in\mathcal B\big)$
are the optimal solutions to the linear programs in
\eqref{eq:first-dual} and
\eqref{eq:second-dual}, respectively.

To complete the proof, it suffices to prove
\eqref{eq:product-weight-bound}.
Consider an arbitrary but fixed
$\mathcal R\subseteq\mathcal A\otimes\mathcal B$.
For each $a\in\bigcup_{A\in\mathcal A}A$, we first let
\begin{align}
\mathcal B_a\triangleq
\Big\{B\in\mathcal B:~
\textup{there exists }A\in\mathcal A
~\textup{such that}~
a\in A~\textup{and}~A\times B\in\mathcal R\Big\}.
\label{eq:definition-of-image-section}
\end{align}
Then, we have
\begin{align}
\sum_{A\times B\in\mathcal R}w_{A\times B}
&=\sum_{B\in\mathcal B}w_B^{(2)}\cdot
\sum_{ A\in\mathcal A\;
\textup{s.t.}\;A\times B\in\mathcal R}
w_A^{(1)}
\label{eq:product-weight-equality}\\
&\leq\sum_{B\in\mathcal B}w_B^{(2)}\cdot
\bigg|
\bigcup_{ A\in\mathcal A\;
\textup{s.t.}\;A\times B\in\mathcal R}
A\;\bigg|^\alpha
\label{eq:single-letter-weight-bound}\\
&=\sum_{B\in\mathcal B}w_B^{(2)}\cdot
\bigg|\bigg\{ \textup{all}~
a\in\bigcup_{A\in\mathcal A}A~
\textup{s.t.}~B\in\mathcal B_a\bigg\}\bigg|^\alpha
\label{eq:product-weight-intermediate}\\
&=\sum_{B\in\mathcal B}
\bigg(
\sum_{a\in\bigcup_{A\in\mathcal A}A
\;\textup{s.t.}\;B\in\mathcal B_a}
\big(w_B^{(2)}\big)^{1/\alpha}
\bigg)^\alpha,
\label{eq:product-weight-reformulation}
\end{align}
where the equality~\eqref{eq:product-weight-equality}
follows from \eqref{eq:product-dual-variable};
the inequality~\eqref{eq:single-letter-weight-bound}
follows from the constraints in \eqref{eq:first-dual}
and the nonnegativity of $w_B^{(2)}$ for all
$B\in\mathcal B$;
the equality~\eqref{eq:product-weight-intermediate}
follows from \eqref{eq:definition-of-image-section};
and the equality~\eqref{eq:product-weight-reformulation}
follows from the fact that for each $B\in\mathcal B$,
\begin{align*}
w_B^{(2)}\cdot
\bigg|\bigg\{\textup{all}~
a\in\bigcup_{A\in\mathcal A}A~
\textup{s.t.}~B\in\mathcal B_a\bigg\}\bigg|^\alpha
=
\bigg(
\sum_{ a\in\bigcup_{A\in\mathcal A}A
\;\textup{s.t.}\;B\in\mathcal B_a}
\big(w_B^{(2)}\big)^{1/\alpha}
\bigg)^\alpha.
\end{align*}

In the following, we further upper bound the right-hand side of
\eqref{eq:product-weight-reformulation}.
We recall that Minkowski's inequality states that for
any real number $\alpha\geq1$ and any nonnegative real
numbers $u_{i,j}$, $1\leq i\leq m$, $1\leq j\leq n$,
\begin{align*}
\Bigg(
\sum_{j=1}^n
\bigg(\sum_{i=1}^m u_{i,j}\bigg)^\alpha
\Bigg)^{1/\alpha}
\leq
\sum_{i=1}^m
\bigg(\sum_{j=1}^n u_{i,j}^\alpha\bigg)^{1/\alpha}, 
\end{align*}
or equivalently,
\begin{align}
\sum_{j=1}^n
\bigg(\sum_{i=1}^m u_{i,j}\bigg)^\alpha
\leq
\Bigg(
\sum_{i=1}^m
\bigg(\sum_{j=1}^n u_{i,j}^\alpha\bigg)^{1/\alpha}
\Bigg)^\alpha.
\label{eq:minkowski-equivalent}
\end{align}
For each $a\in\bigcup_{A\in\mathcal A}A$ and each
$B\in\mathcal B$, we let
\begin{align}
\bar{w}_{a,B}=
\begin{cases}
\;\big(w_B^{(2)}\big)^{1/\alpha}
&\quad\textup{if }B\in\mathcal B_a,\\
\;0&\quad\textup{otherwise}.
\end{cases}
\label{eq:minkowski-variable}
\end{align}
By Minkowski's inequality in \eqref{eq:minkowski-equivalent},
we have
\begin{align}
\sum_{B\in\mathcal B}
\Bigg(
\sum_{a\in\bigcup_{A\in\mathcal A}A}
\bar{w}_{a,B}
\Bigg)^\alpha
\leq
\Bigg(
\sum_{a\in\bigcup_{A\in\mathcal A}A}
\bigg(
\sum_{B\in\mathcal B}\bar{w}_{a,B}^\alpha
\bigg)^{1/\alpha}
\Bigg)^\alpha.
\label{eq:minkowski-inequality}
\end{align}
By the definition of $\bar{w}_{a,B}$ in
\eqref{eq:minkowski-variable}, the inequality
\eqref{eq:minkowski-inequality} can be equivalently
written as
\begin{align}
\sum_{B\in\mathcal B}
\Bigg(
\sum_{\textup{all}\;a\in\bigcup_{A\in\mathcal A}A
\;\textup{s.t.}\;B\in\mathcal B_a}
\big(w_B^{(2)}\big)^{1/\alpha}
\Bigg)^\alpha
\leq
\Bigg(
\sum_{a\in\bigcup_{A\in\mathcal A}A}
\bigg(
\sum_{B\in\mathcal B_a}w_B^{(2)}
\bigg)^{1/\alpha}
\Bigg)^\alpha.
\label{eq:minkowski-weight-bound}
\end{align}

Combining \eqref{eq:product-weight-reformulation}
and \eqref{eq:minkowski-weight-bound}, we obtain that 
\begin{align}
\sum_{A\times B\in\mathcal R}w_{A\times B}
\leq
\Bigg(
\sum_{a\in\bigcup_{A\in\mathcal A}A}
\bigg(
\sum_{B\in\mathcal B_a}w_B^{(2)}
\bigg)^{1/\alpha}
\Bigg)^\alpha.
\label{eq:product-weight-upper-bound}
\end{align}
By the constraints in \eqref{eq:second-dual}, for each
$a\in\bigcup_{A\in\mathcal A}A$, we have
\begin{align}
\sum_{B\in\mathcal B_a}w_B^{(2)}
\leq
\bigg|\bigcup_{B\in\mathcal B_a}B\;\bigg|^\alpha.
\label{eq:second-dual-weight-bound}
\end{align}
It thus follows from \eqref{eq:product-weight-upper-bound}
and \eqref{eq:second-dual-weight-bound} that
\begin{align}
\sum_{A\times B\in\mathcal R}w_{A\times B}
\leq
\bigg(
\sum_{a\in\bigcup_{A\in\mathcal A}A}
\bigg|\bigcup_{B\in\mathcal B_a}B\;\bigg|
\bigg)^\alpha.
\label{eq:dual-constraint-inequality}
\end{align}

Further, we consider 
\begin{align}
\sum_{a\in\bigcup_{A\in\mathcal A}A}
\bigg|\bigcup_{B\in\mathcal B_a}B\;\bigg|&=\sum_{a\in\bigcup_{A\in\mathcal A}A}
\bigg|\{a\}\times
\bigg(\bigcup_{B\in\mathcal B_a}B\bigg)\bigg|\nonumber\\
&=\bigg|\bigcup_{a\in\bigcup_{A\in\mathcal A}A}
\bigg(\{a\}\times\bigcup_{B\in\mathcal B_a}B\bigg)\bigg|\label{eq:image-cardinality-decomposition0}\\
&=\bigg|\bigcup_{A\times B\in\mathcal R}(A\times B)\bigg|,\label{eq:image-cardinality-decomposition}
\end{align}
where the  equality \eqref{eq:image-cardinality-decomposition0} follows from the fact that
the sets
$\{a\}\times\big(\bigcup_{B\in\mathcal B_a}B\big)$,
$a\in\bigcup_{A\in\mathcal A}A$, are pairwise disjoint; and the equality \eqref{eq:image-cardinality-decomposition} follows from \eqref{eq:definition-of-image-section}.
With \eqref{eq:dual-constraint-inequality} and
\eqref{eq:image-cardinality-decomposition}, we obtain that
\begin{align*}
\sum_{A\times B\in\mathcal R}w_{A\times B}
\leq
\bigg|\bigcup_{A\times B\in\mathcal R}
(A\times B)\;\bigg|^\alpha.
\end{align*}
The theorem is thus proved.
\end{IEEEproof} 

The following corollary is a straightforward consequence of
Theorem~\ref{lem:exact-tensorization}.

\begin{cor}\label{cor:exact-tensorization}
Consider a family $\mathcal A$ of nonempty finite sets. Then, for
 any real number
$\alpha\geq1$,
\begin{align*}
\Gamma_\alpha(\mathcal A^{\otimes k})
=\big(\Gamma_\alpha(\mathcal A)\big)^k,\qquad\forall~k\geq 1.
\end{align*}
\end{cor}

\subsection{The Partitioning Problem}

In this subsection, we introduce the notion of the
$t$-partition number of a set family.
By using the multiplicative property of the
$\alpha$-covering number, we prove lower and upper
bounds on the $t$-partition number of the Cartesian
powers of a set family in terms of its
$\alpha$-covering numbers.

Consider 
a family $\mathcal A$ of nonempty finite sets.
For each positive integer $t$,  the \emph{$t$-partition number}
of $\mathcal A$, denoted by $N_t(\mathcal A)$, is defined by 
\begin{align}
N_t(\mathcal A)
\triangleq
\min_{\textup{all partitions }
(\mathcal P_1,\mathcal P_2,\cdots,\mathcal P_t)
\textup{ of }\mathcal A}~
\max_{1\leq i\leq t}
\bigg|\bigcup_{A\in\mathcal P_i}
A\;\bigg|,
\label{eq:optimal-partition}
\end{align}
where some of the subfamilies
$\mathcal P_1,\mathcal P_2,\cdots,\mathcal P_t$
are allowed to be empty.
We readily see that $N_t(\mathcal A)$ is
nonincreasing with respect to $t$, and 
\begin{align}
N_t(\mathcal A)=\begin{cases}
\big| \bigcup_{A\in\mathcal{A}}
\,A  \big|&\quad\text{if}~t=1,\\[1mm]
\max_{A\in\mathcal{A}}
|A |&\quad\text{if}~t\geq|\mathcal A|.
\end{cases}\label{spec-case-Nt}
\end{align}

In the following theorem, we present lower and upper bounds
on the $t$-partition number of the Cartesian powers of
$\mathcal A$ in terms of the $\alpha$-covering numbers
of $\mathcal A$.


\begin{theorem}\label{thm:partition-number-bounds}
Consider a family $\mathcal A$ of nonempty finite sets. Then,
for any positive integers $k$ and $t$,
\begin{align*}
\sup_{\alpha\geq1}
\bigg(\frac{\big(\Gamma_\alpha(\mathcal A)\big)^k}{t}
\bigg)^{1/\alpha}
\leq N_t(\mathcal A^{\otimes k})
\leq \epsilon_k\cdot
\sup_{\alpha\geq1}
\bigg(\frac{\big(\Gamma_\alpha(\mathcal A)\big)^k}{t}
\bigg)^{1/\alpha},
\end{align*}
where    $\epsilon_k$ is a positive real number depending
only on $\mathcal A$ and $k$, and
$\lim_{k\rightarrow+\infty} \epsilon_k^{1/k}=1$. 
\end{theorem}

\begin{remark}
\label{rem:partition-number-bounds}
We note that the lower and upper bounds on
$N_t(\mathcal A^{\otimes k})$ in
Theorem~\ref{thm:partition-number-bounds}
are asymptotically equal on the exponential scale.
To be specific, by Theorem~\ref{thm:partition-number-bounds},
for any positive integers $k$ and $t$, we have
\begin{align*}
0
&\leq\frac{\log N_t(\mathcal A^{\otimes k})}{k}
-\sup_{\alpha\geq1}
\frac{\log\Gamma_\alpha(\mathcal A)-\frac{1}{k}\log t}
{\alpha}\leq\frac{\log\epsilon_k}{k}.
\end{align*}
Since $\epsilon_k$ depends only on $\mathcal A$ and $k$,
and $\lim_{k\rightarrow+\infty}\epsilon_k^{1/k}=1$,
we readily see that 
\begin{align*}
\lim_{k\rightarrow+\infty}
\bigg(
\frac{\log N_t(\mathcal A^{\otimes k})}{k}
-\sup_{\alpha\geq1}
\frac{\log\Gamma_\alpha(\mathcal A)-\frac{1}{k}\log t}
{\alpha}
\bigg)=0,\qquad\forall~t\geq 1.
\end{align*} 
Thus, Theorem~\ref{thm:partition-number-bounds}
gives an asymptotic characterization of the
$t$-partition number of $\mathcal A^{\otimes k}$
in terms of the $\alpha$-covering numbers of
$\mathcal A$.
\end{remark}

To prove Theorem~\ref{thm:partition-number-bounds},
we first present some notation and a lemma.
Let $\mathcal A$  be a family of nonempty finite sets.
For any positive integer $k$, a subfamily
$\boldsymbol{\mathcal P}$ of $\mathcal A^{\otimes k}$
is said to be \emph{regular} if there exist $k$
nonempty subfamilies $\mathcal P_1,\mathcal P_2,
\cdots,\mathcal P_k$ of $\mathcal A$ such that
$\boldsymbol{\mathcal P}=\mathcal P_1\otimes
\mathcal P_2\otimes\cdots\otimes\mathcal P_k$.

Consider $\ell$ nonempty subfamilies
$\boldsymbol{\mathcal P}_1,\boldsymbol{\mathcal P}_2,
\cdots,\boldsymbol{\mathcal P}_\ell$
of $\mathcal A^{\otimes k}$.
We say that 
$\{\boldsymbol{\mathcal P}_1,\boldsymbol{\mathcal P}_2,
\cdots,\boldsymbol{\mathcal P}_\ell\}$
is an \emph{$\ell$-covering} of $\mathcal A^{\otimes k}$ if
$\bigcup_{j=1}^\ell\boldsymbol{\mathcal P}_j
=\mathcal A^{\otimes k}$.
Furthermore, such an $\ell$-covering is said to be
\emph{regular} if for each $1\leq j\leq\ell$,
$\boldsymbol{\mathcal P}_j$ is a regular subfamily
of $\mathcal A^{\otimes k}$.

\begin{lemma}\label{lem:partition-regular-subfamily}
Let $(R_1,R_2)$ be a pair of real numbers such that
$
0\leq R_1\leq\log\big|\bigcup_{A\in\mathcal A}A\big|,
$ $
0\leq R_2\leq\log|\mathcal A|,
$
and $\alpha R_1+R_2\geq\log\Gamma_\alpha(\mathcal A)$
for all $\alpha\geq1$.
Then, for any positive integer $k$ and any nonempty
subfamily $\boldsymbol{\mathcal B}$ of
$\mathcal A^{\otimes k}$, there exists a regular
subfamily $\boldsymbol{\mathcal P}$ of
$\mathcal A^{\otimes k}$ such that
\begin{align*}
\bigg|\bigcup_{\boldsymbol A\in\boldsymbol{\mathcal P}}
\boldsymbol A\;\bigg|
\leq2^{k(R_1+\delta_k)}
\quad\textup{ and }\quad
|\boldsymbol{\mathcal B}\cap\boldsymbol{\mathcal P}|
\geq|\boldsymbol{\mathcal B}|\cdot
2^{-k(R_2+\delta_k)},
\end{align*}
where $\delta_k$ is a positive real number depending
only on $\mathcal A$ and $k$, and
$\lim_{k\rightarrow+\infty}\delta_k=0$.
\end{lemma}

\begin{IEEEproof}
Let $(R_1,R_2)$ be a pair of real numbers such that
$
0\leq R_1\leq\log\big|\bigcup_{A\in\mathcal A}A\big|,
$ $
0\leq R_2\leq\log|\mathcal A|,
$
and $\alpha R_1+R_2\geq\log\Gamma_\alpha(\mathcal A)$
for all $\alpha\geq1$.
Consider an arbitrary positive integer $k$ and an
arbitrary nonempty subfamily $\boldsymbol{\mathcal B}$
of $\mathcal A^{\otimes k}$.
For each nonempty subfamily~$\mathcal P$ of $\mathcal A$,
we let
\begin{align}
d(\mathcal P)\triangleq
\log\bigg|\bigcup_{A\in\mathcal P}A\;\bigg|-R_1.\label{def-d P}
\end{align}
We claim that 
\begin{align}
0\leq d(\mathcal A)\leq  R_2.\label{eq:d-A-bound}
\end{align}
To be specific, by $R_1\leq\log\big|\bigcup_{A\in\mathcal A}A\big|$, we can see that 
$$d(\mathcal A)=\log\bigg|\bigcup_{A\in\mathcal A}A\;\bigg|-R_1\geq 0.$$
On the other hand, we have
\begin{equation*} 
 d(\mathcal A)=\log\bigg|\bigcup_{A\in\mathcal A}A\;\bigg|-R_1
=\log\Gamma_1(\mathcal A)-R_1
\leq R_2, 
\end{equation*}
where  
the second equality follows from $\Gamma_1(\mathcal A)=
\big|\bigcup_{A\in\mathcal{A}}
\,A \big|$ in
Lemma~\ref{lem:gamma1-properties}, 
and the last inequality follows from $\alpha R_1+R_2\geq\log\Gamma_\alpha(\mathcal A)$ with $\alpha=1$.

Furthermore, we let $D$ be the maximum of $|d(\mathcal P)|$
over all nonempty subfamilies $\mathcal P$ of
$\mathcal A$, i.e.,
\begin{align}
D\triangleq
\max_{\textup{all}\;\mathcal P\subseteq\mathcal A
\;\textup{s.t.}\;\mathcal P\ne\emptyset}
|d(\mathcal P)|.\label{def-D}
\end{align}
Since $0\leq R_1\leq\log\big|\bigcup_{A\in\mathcal A}A\big|$
and
$
0\leq\log\big|\bigcup_{A\in\mathcal P}A\big|
\leq\log\big|\bigcup_{A\in\mathcal A}A\big|
$
for all nonempty subfamilies $\mathcal P$ of $\mathcal A$,
by \eqref{def-d P} and \eqref{def-D}, we readily see that
\begin{align}
0\leq D\leq\log\bigg|\bigcup_{A\in\mathcal A}A\;\bigg|.
\label{eq:partition-D-bound}
\end{align}

We next prove that for any probability distribution $q$
on $\mathcal A$ and any real number $\alpha$, there exists
a nonempty subfamily $\mathcal P$ of $\mathcal A$ such that
\begin{align}
\sum_{A\in\mathcal P}q(A)
\geq\exp_2\big[\alpha d(\mathcal P)-R_2\big],
\label{eq:amp-selection}
\end{align}
where $\exp_2[z]\triangleq 2^z$ for any real number $z$.
Towards this end, we consider two cases below.

\noindent\textbf{Case 1:} $\alpha\geq1$.

For this case, by Lemma~\ref{lem:gamma-selection},
there exists a nonempty subfamily $\mathcal P$ of
$\mathcal A$ such that
\begin{align*}
\sum_{A\in\mathcal P}q(A)
&\geq
\frac{\;\big|\bigcup_{A\in\mathcal P}A\big|^\alpha\;}
{\Gamma_\alpha(\mathcal A)}\\
&\geq
\frac{\;\big|\bigcup_{A\in\mathcal P}A\big|^\alpha\;}
{\exp_2[\alpha R_1+R_2]}\\
&=\exp_2\bigg[\alpha\bigg(
\log\Big|\bigcup_{A\in\mathcal P}A\Big|-R_1
\bigg)-R_2\bigg]\\
&=\exp_2\big[\alpha d(\mathcal P)-R_2\big],
\end{align*}
where the second inequality follows from
 $\alpha R_1+R_2\geq\log\Gamma_\alpha(\mathcal A)$, and the last
equality follows from the definition of $d(\mathcal P)$
(cf.~\eqref{def-d P}).

\noindent\textbf{Case 2:} $\alpha<1$.

For this case, by taking $\mathcal P=\mathcal A$, we have
\begin{align*}
\sum_{A\in\mathcal A}q(A)
=1\geq\exp_2\big[d(\mathcal A)-R_2\big]
\geq\exp_2\big[\alpha d(\mathcal A)-R_2\big],
\end{align*}
where the two inequalities follow from $0\leq d(\mathcal A)\leq R_2$
(cf.~\eqref{eq:d-A-bound}).

For the given subfamily
$\boldsymbol{\mathcal B}\subseteq\mathcal A^{\otimes k}$,
we successively choose $k$ nonempty subfamilies
$\mathcal P_1,\mathcal P_2,\cdots,\mathcal P_k$
of $\mathcal A$ to construct a regular subfamily
$\boldsymbol{\mathcal P}
=\mathcal P_1\otimes\mathcal P_2\otimes\cdots
\otimes\mathcal P_k$
of $\mathcal A^{\otimes k}$ as follows.

\begin{itemize}
\item \textbf{Initialization:}
We first let $\boldsymbol{\mathcal B}_1
=\boldsymbol{\mathcal B}$, $\alpha_1=0$,
and $\mathcal P_1=\mathcal A$.
We let $q_1$ be the probability distribution on
$\mathcal A$ given by
\begin{align*}
q_1(A)\triangleq
\frac{1}{|\boldsymbol{\mathcal B}_1|}\cdot
\big|\big\{\boldsymbol A= A_1\times A_2\times\cdots\times A_k\in\boldsymbol{\mathcal B}_1:~
A_1=A\big\}\big|,
\qquad\forall~A\in\mathcal A.
\end{align*}
Since $R_2\geq0$, we readily see that
\begin{align*}
\sum_{A\in\mathcal P_1}q_1(A)
=\sum_{A\in\mathcal A}q_1(A)
=1\geq\exp_2[-R_2]
=\exp_2\big[\alpha_1d(\mathcal P_1)-R_2\big].
\end{align*}

\item \textbf{Inductive step:}
Suppose that $i-1$ nonempty subfamilies
$\mathcal P_1,\mathcal P_2,\cdots,\mathcal P_{i-1}$
of $\mathcal A$ have been chosen for some
$2\leq i\leq k$.
We let
\begin{align}
\boldsymbol{\mathcal B}_i
\triangleq
\big\{\boldsymbol A= A_1\times A_2\times\cdots\times A_k\in\boldsymbol{\mathcal B}:~
A_j\in\mathcal P_j,\ 1\leq j\leq i-1\big\},
\label{eq:partition-B-definition}
\end{align}
and
\begin{align}
\alpha_i\triangleq
\frac{1}{\sqrt k}\sum_{j=1}^{i-1}d(\mathcal P_j).
\label{eq:partition-alpha-definition}
\end{align}

\textbf{Case 1:}
$\boldsymbol{\mathcal B}_i\ne\emptyset$.
For this case, we let $q_i$ be the probability
distribution on $\mathcal A$ given by
\begin{align}
q_i(A)\triangleq
\frac{1}{|\boldsymbol{\mathcal B}_i|}\cdot
\big|\big\{\boldsymbol A= A_1\times A_2\times\cdots\times A_k\in\boldsymbol{\mathcal B}_i:~
A_i=A\big\}\big|,
\qquad\forall~A\in\mathcal A.
\label{eq:partition-coordinate-distribution}
\end{align}
By \eqref{eq:amp-selection} with $q=q_i$ and
$\alpha=\alpha_i$, we choose a nonempty subfamily
$\mathcal P_i$ of $\mathcal A$ such that
\begin{align}
\sum_{A\in\mathcal P_i}q_i(A)
\geq\exp_2\big[\alpha_i d(\mathcal P_i)-R_2\big].
\label{eq:partition-coordinate-selection}
\end{align}

\textbf{Case 2:}
$\boldsymbol{\mathcal B}_i=\emptyset$.
For this case, we stop choosing subfamilies of
$\mathcal A$.
\end{itemize}
We note that \eqref{eq:partition-B-definition},
\eqref{eq:partition-alpha-definition},
\eqref{eq:partition-coordinate-distribution},
and \eqref{eq:partition-coordinate-selection}
also hold for $i=1$ (see the initialization step).

In the following, we prove that $k$ nonempty
subfamilies $\mathcal P_1,\mathcal P_2,\cdots,
\mathcal P_k$ of $\mathcal A$ can be successively
chosen by the above procedure.
To this end, for an arbitrary $2\leq i\leq k$,
we assume that $\mathcal P_1,\mathcal P_2,\cdots,
\mathcal P_{i-1}$ have been chosen, which implies that
$\boldsymbol{\mathcal B}_j\ne\emptyset$ for all
$1\leq j\leq i-1$.
It suffices to prove that $\boldsymbol{\mathcal B}_i$
is also nonempty.
By \eqref{eq:partition-B-definition}, we have
\begin{align}
\boldsymbol{\mathcal B}_i
&=\big\{\boldsymbol A= A_1\times A_2\times\cdots\times A_k\in\boldsymbol{\mathcal B}:~
A_j\in\mathcal P_j,\ 1\leq j\leq i-1\big\}
\nonumber\\
&=\big\{\boldsymbol A= A_1\times A_2\times\cdots\times A_k\in\boldsymbol{\mathcal B}_{i-1}:~
A_{i-1}\in\mathcal P_{i-1}\big\}.
\label{eq:partition-B-recursion}
\end{align}
By \eqref{eq:partition-B-recursion}, we consider
\begin{align}
\frac{|\boldsymbol{\mathcal B}_i|}
{|\boldsymbol{\mathcal B}_{i-1}|}
&=\frac{1}{|\boldsymbol{\mathcal B}_{i-1}|}
\big|\big\{\boldsymbol A= A_1\times A_2\times\cdots\times A_k\in\boldsymbol{\mathcal B}_{i-1}:~
A_{i-1}\in\mathcal P_{i-1}\big\}\big|
\nonumber\\
&=\sum_{A\in\mathcal P_{i-1}}
\frac{1}{|\boldsymbol{\mathcal B}_{i-1}|}
\big|\big\{\boldsymbol A= A_1\times A_2\times\cdots\times A_k\in\boldsymbol{\mathcal B}_{i-1}:~
A_{i-1}=A\big\}\big|
\nonumber\\
&=\sum_{A\in\mathcal P_{i-1}}q_{i-1}(A),
\label{eq:partition-coordinate-ratio0}
\end{align}
where the last equality follows from the definition
of $q_{i-1}$ (cf.\
\eqref{eq:partition-coordinate-distribution}
with $i$ replaced by $i-1$).
With~\eqref{eq:partition-coordinate-selection},
we continue to consider
\eqref{eq:partition-coordinate-ratio0}:
\begin{align}
\frac{|\boldsymbol{\mathcal B}_i|}
{|\boldsymbol{\mathcal B}_{i-1}|}
=\sum_{A\in\mathcal P_{i-1}}q_{i-1}(A)
\geq\exp_2\big[\alpha_{i-1}d(\mathcal P_{i-1})
-R_2\big]>0.
\label{eq:amp-ratio}
\end{align}
Since $\boldsymbol{\mathcal B}_{i-1}\ne\emptyset$,
it follows from \eqref{eq:amp-ratio} that
$\boldsymbol{\mathcal B}_i\ne\emptyset$.

With the $k$ nonempty subfamilies
$\mathcal P_1,\mathcal P_2,\cdots,\mathcal P_k$
of $\mathcal A$ chosen by the above procedure,
we let
$$\boldsymbol{\mathcal P}
=\mathcal P_1\otimes\mathcal P_2\otimes\cdots
\otimes\mathcal P_k.$$
Further, we  define $\boldsymbol{\mathcal B}_{k+1}$
and $\alpha_{k+1}$ by
\eqref{eq:partition-B-definition} and
\eqref{eq:partition-alpha-definition}
with $i=k+1$, respectively, i.e.,
\begin{align}
\boldsymbol{\mathcal B}_{k+1}
=\big\{ \boldsymbol A= A_1\times A_2\times\cdots\times A_k\in\boldsymbol{\mathcal B}:~
A_j\in\mathcal P_j,\ 1\leq j\leq k\big\},
\label{eq:partition-last-B}
\end{align}
and
\begin{align}
\alpha_{k+1}
=\frac{1}{\sqrt k}\sum_{j=1}^k d(\mathcal P_j).
\label{eq:partition-last-alpha}
\end{align}
By \eqref{eq:partition-last-B} and
\eqref{eq:partition-coordinate-selection} with $i=k$,
we readily see that \eqref{eq:amp-ratio}
also holds for $i=k+1$, which implies that
$\boldsymbol{\mathcal B}_{k+1}\ne\emptyset$.
Furthermore, by \eqref{eq:partition-last-B},
we have
\begin{align}
\boldsymbol{\mathcal B}_{k+1}
&=\big\{ \boldsymbol A= A_1\times A_2\times\cdots\times A_k\in\boldsymbol{\mathcal B}:~
A_j\in\mathcal P_j,\ 1\leq j\leq k\big\}
\nonumber\\
&=\boldsymbol{\mathcal B}\cap
\big(\mathcal P_1\otimes\mathcal P_2\otimes\cdots
\otimes\mathcal P_k\big) =\boldsymbol{\mathcal B}\cap
\boldsymbol{\mathcal P}.
\label{eq:partition-B-intersection}
\end{align}
Since $\boldsymbol{\mathcal B}_{k+1}\ne\emptyset$,
we have $\boldsymbol{\mathcal B}\cap
\boldsymbol{\mathcal P}\ne\emptyset$.

Now, for the regular subfamily
$\boldsymbol{\mathcal P}
=\mathcal P_1\otimes\mathcal P_2\otimes\cdots
\otimes\mathcal P_k$ of $\mathcal A^{\otimes k}$
constructed above, we first give a lower bound on
$|\boldsymbol{\mathcal B}\cap\boldsymbol{\mathcal P}|$.
By \eqref{eq:amp-ratio}, we have
\begin{align}
\frac{|\boldsymbol{\mathcal B}_i|}
{|\boldsymbol{\mathcal B}_{i-1}|}
\geq\exp_2\big[\alpha_{i-1}d(\mathcal P_{i-1})-R_2\big],
\qquad\forall~2\leq i\leq k+1.
\label{eq:partition-log-coordinate-ratio}
\end{align}
Since $\boldsymbol{\mathcal B}_1
=\boldsymbol{\mathcal B}$ and
$\boldsymbol{\mathcal B}_{k+1}
=\boldsymbol{\mathcal B}\cap\boldsymbol{\mathcal P}$
(cf.~\eqref{eq:partition-B-intersection}),
we consider
\begin{align}
 |\boldsymbol{\mathcal B}\cap\boldsymbol{\mathcal P}| 
&=|\boldsymbol{\mathcal B}|\cdot\prod_{i=2}^{k+1}
\frac{|\boldsymbol{\mathcal B}_i|}
{|\boldsymbol{\mathcal B}_{i-1}|}
\geq|\boldsymbol{\mathcal B}|\cdot\exp_2\bigg[-kR_2+\sum_{i=1}^k\alpha_i d(\mathcal P_i)\bigg],
\label{eq:partition-intersection-estimate}
\end{align}
where the inequality follows from
\eqref{eq:partition-log-coordinate-ratio}.

Next, we consider
$\frac{1}{k}\sum_{i=1}^k\alpha_i d(\mathcal P_i)$.
For each $1\leq i\leq k,$
by \eqref{eq:partition-alpha-definition} and
\eqref{eq:partition-last-alpha}, we readily see that
\begin{align*}
\alpha_{i+1}=\alpha_i+
\frac{d(\mathcal P_i)}{\sqrt k} .
\end{align*}
Then, for each $1\leq i\leq k,$ we have 
\begin{align*}
\alpha_{i+1}^2-\alpha_i^2
&=\left(\alpha_i+
\frac{d(\mathcal P_i)}{\sqrt k}\right)^2
-\alpha_i^2 =\frac{2\alpha_i d(\mathcal P_i)}{\sqrt k}
+\frac{d^2(\mathcal P_i)}{k},
\end{align*}
or equivalently,
\begin{align}
\alpha_i d(\mathcal P_i)
=\frac{\sqrt k}{2}(\alpha_{i+1}^2-\alpha_i^2)
-\frac{d^2(\mathcal P_i)}{2\sqrt k }.
\label{eq:partition-alpha-d-product}
\end{align}
By \eqref{eq:partition-alpha-d-product}, we consider
\begin{align}
\frac{1}{k}\sum_{i=1}^k\alpha_i d(\mathcal P_i)
&=\frac{1}{2\sqrt k}\sum_{i=1}^k
(\alpha_{i+1}^2-\alpha_i^2)
-\frac{1}{2k\sqrt k}\sum_{i=1}^k d^2(\mathcal P_i)
\nonumber\\
&=\frac{\alpha_{k+1}^2-\alpha_1^2}{2\sqrt k}
-\frac{1}{2k\sqrt k}\sum_{i=1}^k d^2(\mathcal P_i).
\label{eq:amp-potential}
\end{align}
Since $\alpha_1=0$ and $|d(\mathcal P_i)|\leq D$
for all $1\leq i\leq k$ (cf.~\eqref{def-D} for the definition of $D$), by
\eqref{eq:amp-potential}, we have
\begin{align}
\frac{1}{k}\sum_{i=1}^k\alpha_i d(\mathcal P_i)
\geq\frac{\alpha_{k+1}^2}{2\sqrt k}
-\frac{kD^2}{2k\sqrt k}
=\frac{\alpha_{k+1}^2-D^2}{2\sqrt k}.
\label{eq:partition-sum-alpha-d-bound}
\end{align}
By \eqref{eq:partition-sum-alpha-d-bound}, we continue to consider  
\eqref{eq:partition-intersection-estimate}:
\begin{align}
 |\boldsymbol{\mathcal B}\cap\boldsymbol{\mathcal P}| 
&\geq|\boldsymbol{\mathcal B}|\cdot\exp_2\bigg[-kR_2+\frac{\sqrt k}{2}(\alpha_{k+1}^2-D^2)\bigg]
\label{eq:partition-intersection-bound0}\\
&\geq|\boldsymbol{\mathcal B}|\cdot\exp_2\bigg[-kR_2-\frac{\sqrt k}{2}D^2\bigg].
\label{eq:partition-intersection-bound}
\end{align}

We next consider
$\big|\bigcup_{\boldsymbol A\in
\boldsymbol{\mathcal P}}\boldsymbol A\big|$.
Since
$\boldsymbol{\mathcal P}
=\mathcal P_1\otimes\mathcal P_2\otimes\cdots
\otimes\mathcal P_k$, we first have
\begin{align}
\bigg|\bigcup_{\boldsymbol A\in\boldsymbol{\mathcal P}}
\boldsymbol A\;\bigg|
& =\prod_{i=1}^k
\bigg|\bigcup_{A\in\mathcal P_i}A\;\bigg|
\nonumber\\
&=\exp_2\bigg[kR_1+\sum_{i=1}^k d(\mathcal P_i)\bigg]
\label{eq:partition-image-estimate0}\\
&=\exp_2\big[kR_1+\sqrt k\alpha_{k+1}\big],
\label{eq:partition-image-estimate}
\end{align}
where 
the  equality \eqref{eq:partition-image-estimate0} follows from the definition
of $d(\mathcal P)$ (cf.~\eqref{def-d P}),
and the  equality \eqref{eq:partition-image-estimate} follows from~\eqref{eq:partition-last-alpha}.
Further, we consider $\alpha_{k+1}$.
Since $\boldsymbol{\mathcal B}\cap
\boldsymbol{\mathcal P}\subseteq
\boldsymbol{\mathcal B}$, by the  inequality  
\eqref{eq:partition-intersection-bound0}, we have
\begin{align*}
1\geq\frac{|\boldsymbol{\mathcal B}\cap\boldsymbol{\mathcal P}|}
{|\boldsymbol{\mathcal B}|}
\geq\exp_2\bigg[-kR_2+\frac{\sqrt k}{2}(\alpha_{k+1}^2-D^2)\bigg].
\end{align*}
This immediately implies that
\begin{align}
\alpha_{k+1}^2\leq2\sqrt k R_2+D^2.
\label{eq:amp-sum-bound}
\end{align}
By \eqref{eq:amp-sum-bound}, we continue to consider
\eqref{eq:partition-image-estimate}:
\begin{align}
\bigg|\bigcup_{\boldsymbol A\in\boldsymbol{\mathcal P}}
\boldsymbol A\;\bigg|
\leq\exp_2\Bigg[k\bigg(R_1+
\sqrt{\frac{2R_2}{\sqrt k}+\frac{D^2}{k}}\bigg)\Bigg].
\label{eq:partition-image-bound}
\end{align}

Since $R_2\leq\log|\mathcal A|$ and
$D\leq\log\big|\bigcup_{A\in\mathcal A}A\big|$
(cf.~\eqref{eq:partition-D-bound}),
by \eqref{eq:partition-intersection-bound} and
\eqref{eq:partition-image-bound}, we readily see that
there exists a positive real number $\delta_k$
depending only on $\mathcal A$ and $k$ with
$\lim_{k\rightarrow+\infty}\delta_k=0$ such that
\begin{align*}
\bigg|\bigcup_{\boldsymbol A\in\boldsymbol{\mathcal P}}
\boldsymbol A\;\bigg|
\leq2^{k(R_1+\delta_k)}
\quad\textup{ and }\quad
|\boldsymbol{\mathcal B}\cap\boldsymbol{\mathcal P}|
\geq|\boldsymbol{\mathcal B}|\cdot
2^{-k(R_2+\delta_k)}.
\end{align*}
We have completed the proof.
\end{IEEEproof} 
\medskip

We now start to prove Theorem~\ref{thm:partition-number-bounds}.

\begin{IEEEproof}[Proof of Theorem~\ref{thm:partition-number-bounds}]
Consider two arbitrary positive integers $k$ and $t$.
We first prove that
\begin{align}
N_t(\mathcal A^{\otimes k})\geq
\sup_{\alpha\geq1}
\bigg(\frac{\big(\Gamma_\alpha(\mathcal A)\big)^k}{t}
\bigg)^{1/\alpha}.
\label{eq:partition-lower-bound}
\end{align}
Let $\alpha\geq1$ be  an arbitrary but fixed real number. 
By the definition of $N_t(\mathcal A^{\otimes k})$ 
(cf.~\eqref{eq:optimal-partition}), we 
let $(\boldsymbol{\mathcal P}_1,\boldsymbol{\mathcal P}_2,
\cdots,\boldsymbol{\mathcal P}_t)$ be a partition of
$\mathcal A^{\otimes k}$ such that
\begin{align}
N_t(\mathcal A^{\otimes k})=
\max_{1\leq i\leq t}
\bigg|\bigcup_{\boldsymbol A\in\boldsymbol{\mathcal P}_i}
\boldsymbol A\;\bigg|.\label{eq:partition-optimal}
\end{align} 
We construct a feasible
solution $(\lambda_{\boldsymbol{\mathcal P}}:~
\boldsymbol{\mathcal P}\subseteq\mathcal A^{\otimes k})$
to the linear program for
$\Gamma_\alpha(\mathcal A^{\otimes k})$
(cf.~\eqref{eq:fractional-cover}), where
\begin{align}
\lambda_{\boldsymbol{\mathcal P}}=
\begin{cases}
\;1&\quad\textup{if}~
\boldsymbol{\mathcal P}=\boldsymbol{\mathcal P}_i
~\textup{for some }1\leq i\leq t
~\textup{with }
\boldsymbol{\mathcal P}_i\ne\emptyset,\\
\;0&\quad\textup{otherwise}.
\end{cases}
\label{eq:partition-feasible-solution}
\end{align}
Since $(\boldsymbol{\mathcal P}_1,
\boldsymbol{\mathcal P}_2,\cdots,
\boldsymbol{\mathcal P}_t)$ is a partition of
$\mathcal A^{\otimes k}$, for each
$\boldsymbol A\in\mathcal A^{\otimes k}$, we readily see that 
\begin{align*}
\sum_{\textup{all}\;\boldsymbol{\mathcal P}
\subseteq\mathcal A^{\otimes k}
\;\textup{s.t.}\;
\boldsymbol A\in\boldsymbol{\mathcal P}}
\lambda_{\boldsymbol{\mathcal P}}=1,
\end{align*}
which implies the feasibility of
$(\lambda_{\boldsymbol{\mathcal P}}:~
\boldsymbol{\mathcal P}\subseteq\mathcal A^{\otimes k})$.
It thus follows from \eqref{eq:fractional-cover} that
\begin{align}
\Gamma_\alpha(\mathcal A^{\otimes k})
&\leq
\sum_{\boldsymbol{\mathcal P}\subseteq\mathcal A^{\otimes k}}
\lambda_{\boldsymbol{\mathcal P}}\cdot
\bigg|\bigcup_{\boldsymbol A\in\boldsymbol{\mathcal P}}
\boldsymbol A\;\bigg|^\alpha
\nonumber\\
&=\sum_{i=1}^t
\bigg|\bigcup_{\boldsymbol A\in\boldsymbol{\mathcal P}_i}
\boldsymbol A\;\bigg|^\alpha
\nonumber\\
&\leq t\cdot
\big(N_t(\mathcal A^{\otimes k})\big)^\alpha,
\label{eq:partition-covering-number-bound}
\end{align}
where the equality follows from
\eqref{eq:partition-feasible-solution},
and the last inequality follows from
\eqref{eq:partition-optimal}.

By 
\eqref{eq:partition-covering-number-bound} and $\Gamma_\alpha(\mathcal A^{\otimes k})=\big(\Gamma_\alpha(\mathcal A)\big)^k$ in Corollary~\ref{cor:exact-tensorization}, we obtain that 
\begin{align*}
N_t(\mathcal A^{\otimes k})
\geq\bigg(\frac{\Gamma_\alpha(\mathcal A^{\otimes k})}{t}
\bigg)^{1/\alpha}=
\bigg(\frac{\big(\Gamma_\alpha(\mathcal A)\big)^k}{t}
\bigg)^{1/\alpha}.
\end{align*}
Since the above inequality holds for all $\alpha\geq1$,
we obtain \eqref{eq:partition-lower-bound}.

We next prove the upper bound on $N_t(\mathcal A^{\otimes k})$
by considering the following two cases.

\noindent\textbf{Case 1:} $t\geq|\mathcal A|^k$.

For this case, we have
\begin{align}
N_t(\mathcal A^{\otimes k})
&=\max_{\boldsymbol A\in\mathcal A^{\otimes k}}
|\boldsymbol A|
=\Big(\max_{A\in\mathcal A}|A|\Big)^k
\label{caset-1}\\
&=\lim_{\alpha\rightarrow+\infty}
\bigg(\frac{\big(\max_{A\in\mathcal A}|A|\big)^{k\alpha}}{t}
\bigg)^{1/\alpha}
\nonumber\\
&=\lim_{\alpha\rightarrow+\infty}
\bigg(\frac{\big(\Gamma_\alpha(\mathcal A)\big)^k}{t}
\bigg)^{1/\alpha}
\label{caset-2}\\
&\leq\sup_{\alpha\geq1}
\bigg(\frac{\big(\Gamma_\alpha(\mathcal A)\big)^k}{t}
\bigg)^{1/\alpha},
\nonumber
\end{align}
where the first equality in \eqref{caset-1} follows from
\eqref{spec-case-Nt}; and the equality \eqref{caset-2}
follows from  Lemma~\ref{lem:gamma-infnity-properties}, i.e.,
$$\lim_{\alpha\rightarrow+\infty}
\big(\Gamma_\alpha(\mathcal A)\big)^{1/\alpha}
=\max_{A\in\mathcal A}|A|.$$ 

\noindent\textbf{Case 2:} $1\leq t<|\mathcal A|^k$.

For this case, we let
\begin{align}
R_1\triangleq\frac{1}{k}\log
\sup_{\alpha\geq1}
\bigg(\frac{\big(\Gamma_\alpha(\mathcal A)\big)^k}{t}
\bigg)^{1/\alpha}
\quad\textup{ and }\quad
R_2\triangleq\frac{1}{k}\log t.
\label{eq:partition-R1-R2}
\end{align}
We first claim that 
\begin{align}
\begin{cases}
0\leq R_1\leq
\log\big|\bigcup_{A\in\mathcal A}A \big|,\\ 
0\leq R_2\leq\log|\mathcal A|,\\
\alpha R_1+R_2\geq\log\Gamma_\alpha(\mathcal A),\quad\forall~\alpha\geq 1.
\end{cases}\label{pfthm-claim}
\end{align}
To be specific, since $1\leq t<|\mathcal A|^k$, we  have
$
0\leq R_2\leq\log|\mathcal A|.$
For each $\alpha\geq1$,
by \eqref{eq:partition-R1-R2} we have 
\begin{align*}
\alpha R_1+R_2\geq\alpha\cdot\frac{1}{k}\log\bigg(\frac{\big(\Gamma_\alpha(\mathcal A)\big)^k}{t}
\bigg)^{1/\alpha}+\frac{1}{k}\log t=\log\Gamma_\alpha(\mathcal A).
\end{align*}
Furthermore, by \eqref{eq:partition-R1-R2} we consider 
\begin{align*}
R_1
\geq\frac{1}{k}\log
\lim_{\alpha\rightarrow+\infty}
\bigg(\frac{\big(\Gamma_\alpha(\mathcal A)\big)^k}{t}
\bigg)^{1/\alpha}=\log\max_{A\in\mathcal A}|A|\geq0,
\end{align*}
where  the equality follows from
Lemma~\ref{lem:gamma-infnity-properties}; and the last
inequality follows from the fact that each set in
$\mathcal A$ is nonempty.
On the other hand, we have
\begin{align*}
R_1
&=\frac{1}{k}\log
\sup_{\alpha\geq1}
\bigg(\frac{\big(\Gamma_\alpha(\mathcal A)\big)^k}{t}
\bigg)^{1/\alpha}\\
& \leq\frac{1}{k}\log
\sup_{\alpha\geq1}
\bigg(\frac{
\big|\bigcup_{A\in\mathcal A}A\big|^{k\alpha}}{t}
\bigg)^{1/\alpha}\\
&\leq\frac{1}{k}\log
\bigg|\bigcup_{A\in\mathcal A}A\;\bigg|^k=\log\bigg|\bigcup_{A\in\mathcal A}A\;\bigg|,
\end{align*}
where   the first inequality follows
from \eqref{eq:gamma-alpha-upper-bound}; and the second
inequality follows from the fact that $t\geq1$.
 
By \eqref{pfthm-claim} and
Lemma~\ref{lem:partition-regular-subfamily},
we obtain that for any nonempty subfamily
$\boldsymbol{\mathcal B}$ of $\mathcal A^{\otimes k}$,
there exists a regular subfamily
$\boldsymbol{\mathcal P}$ of $\mathcal A^{\otimes k}$
such that
\begin{align}
\bigg|\bigcup_{\boldsymbol A\in\boldsymbol{\mathcal P}}
\boldsymbol A\;\bigg|
\leq2^{k(R_1+\delta_k)}
\quad\textup{ and }\quad
|\boldsymbol{\mathcal B}\cap\boldsymbol{\mathcal P}|
\geq|\boldsymbol{\mathcal B}|\cdot
2^{-k(R_2+\delta_k)},
\label{eq:partition-cover-bounds}
\end{align}
where $\delta_k$ is a positive real number depending
only on $\mathcal A$ and $k$, and
$\lim_{k\rightarrow+\infty}\delta_k=0$.

With the above discussion, we successively choose regular
subfamilies of $\mathcal A^{\otimes k}$ to construct
a regular covering of $\mathcal A^{\otimes k}$ as follows.

\begin{itemize}
\item \textbf{Initialization:}
We first let
$\boldsymbol{\mathcal B}_1=\mathcal A^{\otimes k}$.
By \eqref{eq:partition-cover-bounds}, we choose
a regular subfamily $\boldsymbol{\mathcal P}_1$ of
$\mathcal A^{\otimes k}$ such that
\begin{align}
\bigg|\bigcup_{\boldsymbol A\in\boldsymbol{\mathcal P}_1}
\boldsymbol A\;\bigg|
\leq2^{k(R_1+\delta_k)}
\quad\textup{ and }\quad
|\boldsymbol{\mathcal B}_1\cap\boldsymbol{\mathcal P}_1|
\geq|\boldsymbol{\mathcal B}_1|\cdot
2^{-k(R_2+\delta_k)}.
\label{eq:partition-cover-initialization}
\end{align}

\item \textbf{Inductive step:}
Suppose that $\boldsymbol{\mathcal B}_{j-1}$ and
$\boldsymbol{\mathcal P}_{j-1}$ have been obtained for
some $j\geq2$. We let
\begin{align}
\boldsymbol{\mathcal B}_j\triangleq
\boldsymbol{\mathcal B}_{j-1}\setminus
\boldsymbol{\mathcal P}_{j-1}.
\label{eq:partition-cover-B-definition}
\end{align}
If $\boldsymbol{\mathcal B}_j\ne\emptyset$,
by \eqref{eq:partition-cover-bounds}, we choose
a regular subfamily $\boldsymbol{\mathcal P}_j$ of
$\mathcal A^{\otimes k}$ such that
\begin{align}
\bigg|\bigcup_{\boldsymbol A\in\boldsymbol{\mathcal P}_j}
\boldsymbol A\;\bigg|
\leq2^{k(R_1+\delta_k)}
\quad\textup{ and }\quad
|\boldsymbol{\mathcal B}_j\cap\boldsymbol{\mathcal P}_j|
\geq|\boldsymbol{\mathcal B}_j|\cdot
2^{-k(R_2+\delta_k)}.
\label{eq:partition-cover-inductive-step}
\end{align}
Otherwise, we stop choosing regular subfamilies of
$\mathcal A^{\otimes k}$.
\end{itemize}
By \eqref{eq:partition-cover-B-definition},
\eqref{eq:partition-cover-initialization}, and
\eqref{eq:partition-cover-inductive-step}, for each
$j\geq1$ such that $\boldsymbol{\mathcal P}_j$
has been chosen, we have
\begin{align}
|\boldsymbol{\mathcal B}_{j+1}|
&=|\boldsymbol{\mathcal B}_j|-
|\boldsymbol{\mathcal B}_j\cap\boldsymbol{\mathcal P}_j|
\nonumber\\
&\leq|\boldsymbol{\mathcal B}_j|\cdot
\big(1-2^{-k(R_2+\delta_k)}\big)
\label{eq:partition-cover-recursion0}\\
&<|\boldsymbol{\mathcal B}_j|.
\label{eq:partition-cover-recursion}
\end{align}
Since $\boldsymbol{\mathcal B}_1=\mathcal A^{\otimes k}$
is finite, by \eqref{eq:partition-cover-recursion},
there exists a positive integer $\ell$ such that
$\boldsymbol{\mathcal B}_j\ne\emptyset$ for all
$1\leq j\leq\ell$ and
$\boldsymbol{\mathcal B}_{\ell+1}=\emptyset$.
Together with \eqref{eq:partition-cover-B-definition},
we have
$
\bigcup_{j=1}^{\ell}\boldsymbol{\mathcal P}_j
=\boldsymbol{\mathcal B}_1
=\mathcal A^{\otimes k}.
$
This implies that
$\{\boldsymbol{\mathcal P}_1,\boldsymbol{\mathcal P}_2,
\cdots,\boldsymbol{\mathcal P}_\ell\}$ is a regular
$\ell$-covering of $\mathcal A^{\otimes k}$. 

In the following,
we  prove an upper bound on $\ell$.
By successively applying
\eqref{eq:partition-cover-recursion0}, we have
\begin{align*}
1&\leq|\boldsymbol{\mathcal B}_\ell|\\
&\leq|\boldsymbol{\mathcal B}_1|\cdot
\big(1-2^{-k(R_2+\delta_k)}\big)^{\ell-1}\\
&=|\mathcal A|^k\cdot
\big(1-2^{-k(R_2+\delta_k)}\big)^{\ell-1}\\
&\leq|\mathcal A|^k\cdot
\exp_2\big[-(\ell-1)2^{-k(R_2+\delta_k)}\big],
\end{align*}
where the equality follows from
$\boldsymbol{\mathcal B}_1=\mathcal A^{\otimes k}$;
and the last inequality follows from the fact that
$1-z\leq2^{-z}$ for all $0\leq z\leq1$.
This immediately implies that
\begin{align}
\ell\leq1+k\log|\mathcal A|\cdot
2^{k(R_2+\delta_k)}.
\label{eq:partition-cover-ell-bound}
\end{align}

With the above regular $\ell$-covering of
$\mathcal A^{\otimes k}$,  
we let
\begin{align}
\boldsymbol{\mathcal Q}_j\triangleq
\boldsymbol{\mathcal B}_j\cap\boldsymbol{\mathcal P}_j,
\qquad\forall~1\leq j\leq\ell.
\label{eq:partition-Q-definition}
\end{align}
By \eqref{eq:partition-cover-B-definition} and
\eqref{eq:partition-Q-definition}, we readily see that
\begin{align}
\boldsymbol{\mathcal Q}_j
=\boldsymbol{\mathcal B}_j
\setminus\boldsymbol{\mathcal B}_{j+1},
\qquad\forall~1\leq j\leq\ell.
\label{eq:partition-Q-B}
\end{align}
Since $\boldsymbol{\mathcal B}_{j+1}
\subseteq\boldsymbol{\mathcal B}_j$ for all
$1\leq j\leq\ell$, by \eqref{eq:partition-Q-B},
we can see that
$\boldsymbol{\mathcal Q}_i\cap
\boldsymbol{\mathcal Q}_j=\emptyset$
for all $1\leq i<j\leq\ell$.
Further, we have
\begin{align*}
\bigcup_{j=1}^{\ell}\boldsymbol{\mathcal Q}_j
&=\bigcup_{j=1}^{\ell}
\big(\boldsymbol{\mathcal B}_j\setminus
\boldsymbol{\mathcal B}_{j+1}\big)=\boldsymbol{\mathcal B}_1\setminus
\boldsymbol{\mathcal B}_{\ell+1}
=\mathcal A^{\otimes k},
\end{align*}
where the last equality follows from
$\boldsymbol{\mathcal B}_1=\mathcal A^{\otimes k}$
and $\boldsymbol{\mathcal B}_{\ell+1}=\emptyset$.
Thus,
$(\boldsymbol{\mathcal Q}_1,\boldsymbol{\mathcal Q}_2,
\cdots,\boldsymbol{\mathcal Q}_\ell)$
is a partition of $\mathcal A^{\otimes k}$.
For each $1\leq j\leq\ell$, by
\eqref{eq:partition-Q-definition}, we have
$\boldsymbol{\mathcal Q}_j\subseteq
\boldsymbol{\mathcal P}_j$, and hence
\begin{align}
\bigg|\bigcup_{\boldsymbol A\in\boldsymbol{\mathcal Q}_j}
\boldsymbol A\;\bigg|
\leq
\bigg|\bigcup_{\boldsymbol A\in\boldsymbol{\mathcal P}_j}
\boldsymbol A\;\bigg|
\leq2^{k(R_1+\delta_k)},
\label{eq:partition-Q-image-bound}
\end{align}
where the last inequality follows from
\eqref{eq:partition-cover-initialization} and
\eqref{eq:partition-cover-inductive-step}.

Now, with the above partition
$(\boldsymbol{\mathcal Q}_1,\boldsymbol{\mathcal Q}_2,
\cdots,\boldsymbol{\mathcal Q}_\ell)$
of $\mathcal A^{\otimes k}$, we construct a partition
$(\boldsymbol{\mathcal L}_1,\boldsymbol{\mathcal L}_2,
\cdots,\boldsymbol{\mathcal L}_t)$
of $\mathcal A^{\otimes k}$ as follows.
To be specific, we let
$(I_1,I_2,\cdots,I_t)$ be a partition of
$\{1,2,\cdots,\ell\}$ such that
\begin{align}
|I_i|\leq\Big\lceil\,\frac{\ell}{t}\,\Big\rceil,
\qquad\forall~1\leq i\leq t,
\label{eq:partition-index-bound}
\end{align}
where some of the sets $I_1,I_2,\cdots,I_t$
are allowed to be empty.
For each $1\leq i\leq t$, we let
\begin{align}
\boldsymbol{\mathcal L}_i\triangleq
\bigcup_{j\in I_i}\boldsymbol{\mathcal Q}_j.
\label{eq:partition-L-definition}
\end{align}
We readily see that
$(\boldsymbol{\mathcal L}_1,\boldsymbol{\mathcal L}_2,
\cdots,\boldsymbol{\mathcal L}_t)$
is a partition of $\mathcal A^{\otimes k}$.
For each $1\leq i\leq t$, by \eqref{eq:partition-L-definition} we consider
\begin{align}
\bigg|\bigcup_{\boldsymbol A\in\boldsymbol{\mathcal L}_i}
\boldsymbol A\;\bigg|
&=\bigg|\bigcup_{j\in I_i}
\bigg(\bigcup_{\boldsymbol A\in\boldsymbol{\mathcal Q}_j}
\boldsymbol A\bigg)\bigg|
\nonumber\\
&\leq\sum_{j\in I_i}
\bigg|\bigcup_{\boldsymbol A\in\boldsymbol{\mathcal Q}_j}
\boldsymbol A\;\bigg|
\nonumber\\
&\leq|I_i|\cdot2^{k(R_1+\delta_k)}
\label{eq:partition-L-image-bound0}\\
&\leq\Big\lceil\,\frac{\ell}{t}\,\Big\rceil
\cdot2^{k(R_1+\delta_k)},
\label{eq:partition-L-image-bound}
\end{align}
where
the inequality \eqref{eq:partition-L-image-bound0}
follows from \eqref{eq:partition-Q-image-bound},
and the inequality \eqref{eq:partition-L-image-bound}
follows from \eqref{eq:partition-index-bound}.

With the above partition
$(\boldsymbol{\mathcal L}_1,\boldsymbol{\mathcal L}_2,
\cdots,\boldsymbol{\mathcal L}_t)$
of $\mathcal A^{\otimes k}$,
by the definition of $N_t(\mathcal A^{\otimes k})$
(cf.~\eqref{eq:optimal-partition}), we have
\begin{align}
N_t(\mathcal A^{\otimes k})
&\leq\max_{1\leq i\leq t}
\bigg|\bigcup_{\boldsymbol A\in\boldsymbol{\mathcal L}_i}
\boldsymbol A\;\bigg|
\nonumber\\
&\leq\Big\lceil\,\frac{\ell}{t}\,\Big\rceil
\cdot2^{k(R_1+\delta_k)}
\label{eq:partition-upper-estimate0}\\
&\leq\Big(\frac{\ell}{t}+1\Big)
\cdot2^{k(R_1+\delta_k)},
\label{eq:partition-upper-estimate1}
\end{align}
where the inequality \eqref{eq:partition-upper-estimate0}
follows from \eqref{eq:partition-L-image-bound}.

By \eqref{eq:partition-cover-ell-bound} and
$2^{kR_2}=t$ (cf.~\eqref{eq:partition-R1-R2}),
we continue to consider
\eqref{eq:partition-upper-estimate1}:
\begin{align}
N_t(\mathcal A^{\otimes k})
&\leq\Big(\frac{1}{t}
+k\log|\mathcal A|\cdot2^{k\delta_k}+1\Big)
\cdot2^{k(R_1+\delta_k)}
\nonumber\\
&\leq\big(2+k\log|\mathcal A|\cdot2^{k\delta_k}\big)
\cdot2^{k(R_1+\delta_k)}
\nonumber\\
&\leq\big(2+k\log|\mathcal A|\big)\cdot
2^{2k\delta_k}\cdot2^{kR_1},
\label{eq:partition-upper-estimate}
\end{align}
where the second inequality follows from $t\geq1$,
and the last inequality follows from $\delta_k>0$.

Together with \eqref{eq:partition-R1-R2}, by
\eqref{eq:partition-upper-estimate}, we obtain that
\begin{align}
N_t(\mathcal A^{\otimes k})
\leq
\big(2+k\log|\mathcal A|\big)\cdot
2^{2k\delta_k}\cdot
\sup_{\alpha\geq1}
\bigg(\frac{\big(\Gamma_\alpha(\mathcal A)\big)^k}{t}
\bigg)^{1/\alpha}.
\label{eq:partition-upper-bound-final}
\end{align}
Since $\delta_k$ depends only on $\mathcal A$ and $k$,
and $\lim_{k\rightarrow+\infty}\delta_k=0$, we have
\begin{align*}
\lim_{k\rightarrow+\infty}
\Big[\big(2+k\log|\mathcal A|\big)\cdot
2^{2k\delta_k}\Big]^{1/k}
&=\lim_{k\rightarrow+\infty}
\big(2+k\log|\mathcal A|\big)^{1/k}
\cdot2^{2\delta_k}=1.
\end{align*}
Thus, by \eqref{eq:partition-upper-bound-final},
there exists a real number $\epsilon_k\geq1$
depending only on $\mathcal A$ and $k$ with
$\lim_{k\rightarrow+\infty}\epsilon_k^{1/k}=1$
such that
\begin{align*}
N_t(\mathcal A^{\otimes k})
\leq\epsilon_k\cdot
\sup_{\alpha\geq1}
\bigg(\frac{\big(\Gamma_\alpha(\mathcal A)\big)^k}{t}
\bigg)^{1/\alpha}.
\end{align*} 

Combining the results for the above two cases,
we obtain the desired upper bound on
$N_t(\mathcal A^{\otimes k})$.
We have completed the proof.
\end{IEEEproof}

\section{Characterization of the Rate Region $\mathcal R(X,Y;f)$}
\label{sec:rate-region}

In this section, we give a single-letter characterization
of the rate region $\mathcal R(X,Y;f)$ for the model
$(X,Y;f)$.
Toward this end, we first consider the partitioning
problem for a set family induced by the model $(X,Y;f)$.
With the results on the partitioning problem obtained
in the previous section, we then characterize the
rate region $\mathcal R(X,Y;f)$.

\subsection{A Related Partitioning Problem}
\label{sec:related-partitioning}

Consider the model $(X,Y;f)$ of asymmetric zero-error distributed
function compression. 
For any positive integer~$k$, we consider an arbitrary
admissible $k$-shot code
$\mbC=\{\phi_1,\phi_2;~\psi\}$ for the model $(X,Y;f)$.
We note that the domain of $\phi_2$ is $\mathcal Y^k$
and thus
\begin{align*}
1\leq|\Im\,\phi_2|\leq|\mathcal Y|^k.
\end{align*}
For any positive integer $m$ with
$1\leq m\leq|\mathcal Y|^k$, we define
\begin{align}
\chi_m^{(k)}\triangleq
\min\Big\{|\Im\,\phi_1|:~
&\mbC=\{\phi_1,\phi_2;~\psi\}
~\textup{is an admissible $k$-shot code } \nonumber\\
&\textup{for the model $(X,Y;f)$ with }
|\Im\,\phi_2|=m\Big\}.
\label{eq:definition-chi-m}
\end{align}
We remark that for any encoding function $\phi_2$
with $|\Im\,\phi_2|=m$, there always exist an encoding
function~$\phi_1$ and a decoding function $\psi$
such that $\mbC=\{\phi_1,\phi_2;~\psi\}$ is an
admissible $k$-shot code.
To be specific, we let
\begin{align*}
\phi_1(\boldsymbol x,\boldsymbol y)
=f(\boldsymbol x,\boldsymbol y),
\qquad\forall~(\boldsymbol x,\boldsymbol y)
\in\mathcal S_{XY}^{\,k},
\end{align*}
regardless of $\phi_2$, and let
$\psi(\beta,\gamma)=\beta$ for all
$(\beta,\gamma)\in\Im\,\phi_1\times\Im\,\phi_2$.
We readily see that the code $\mbC$ is admissible.
Thus, $\chi_m^{(k)}$ is well defined for each positive
integer $m$ with $1\leq m\leq|\mathcal Y|^k$.

For each $y\in\mathcal Y$, we let~$F_y$ be the set of all the function values
$f(x,y)$ for all $x\in\mathcal X$ such that
$(x,y)\in\mathcal S_{XY}$, i.e.,
\begin{align}
F_y\triangleq
\big\{f(x,y):~
x\in\mathcal X~\textup{s.t.}~
(x,y)\in\mathcal S_{XY}\big\}.\label{def-F}
\end{align}
We denote by $\mathcal F$ the family of all the
sets $F_y$ for $y\in\mathcal Y$, i.e.,
\begin{align}
\mathcal F\triangleq\big\{F_y:~y\in\mathcal Y\big\}.
\end{align}

Similarly, for any positive integer $k$ and each
$\boldsymbol y\in\mathcal Y^k$,
we let
\begin{align*}
F_{\boldsymbol y}
&\triangleq \big\{f(\boldsymbol x,\boldsymbol y):~
\boldsymbol x\in\mathcal X^k~
\textup{s.t.}~
(\boldsymbol x,\boldsymbol y)\in\mathcal S_{XY}^{\,k}
\big\} .
\end{align*}
Clearly,
$
F_{\boldsymbol y}=F_{y_1}\times F_{y_2}\times\cdots\times F_{y_k}
$ for each
$\boldsymbol y=(y_1,y_2,\cdots,y_k)\in\mathcal Y^k$.
This further implies that 
\begin{align}
\mathcal F^{\otimes k}
=\big\{F_{\boldsymbol y}:~
\boldsymbol y\in\mathcal Y^k\big\}.
\label{eq:F-cartesian-power}
\end{align}

The following theorem establishes a relation between
$\chi_m^{(k)}$ and the $m$-partition number of
$\mathcal F^{\otimes k}$.

\begin{theorem}\label{lem:chi-partition} 
For any positive integer $k$ and any positive integer
$m$ with $1\leq m\leq|\mathcal Y|^k$,
$\chi_m^{(k)}$ is equal to the $m$-partition number
of $\mathcal F^{\otimes k}$, i.e.,
\begin{align*}
\chi_m^{(k)}=N_m(\mathcal F^{\otimes k}).
\end{align*}
\end{theorem}

\begin{IEEEproof}
We first prove that
$\chi_m^{(k)}\geq N_m(\mathcal F^{\otimes k})$.
Let $\mbC=\{\phi_1,\phi_2;~\psi\}$ be an admissible
$k$-shot code for the model $(X,Y;f)$ such that
$|\Im\,\phi_1|=\chi_m^{(k)}$ and $|\Im\,\phi_2|=m$
(cf.~\eqref{eq:definition-chi-m}).
Without loss of generality, we assume that
$\Im\,\phi_2=\{1,2,\cdots,m\}$.
For each $1\leq i\leq m$, we let
\begin{align}
\boldsymbol{\mathcal P}_i\triangleq
\big\{F_{\boldsymbol y}:~
\boldsymbol y\in\mathcal Y^k~
\textup{s.t.}~\phi_2(\boldsymbol y)=i\big\}
\subseteq\mathcal F^{\otimes k}.
\label{eq:chi-induced-subfamily}
\end{align}
By \eqref{eq:F-cartesian-power} and
\eqref{eq:chi-induced-subfamily}, we readily see that
\begin{align}
\bigcup_{i=1}^m\boldsymbol{\mathcal P}_i=\big\{F_{\boldsymbol y}:~
\boldsymbol y\in\mathcal Y^k\big\}
=\mathcal F^{\otimes k}.
\label{eq:chi-induced-covering}
\end{align}

For each $1\leq i\leq m$, by
\eqref{eq:chi-induced-subfamily}, we have
\begin{align}
\bigcup_{\boldsymbol A\in\boldsymbol{\mathcal P}_i}
\boldsymbol A
&=\bigcup_{\textup{all}\;\boldsymbol y\in\mathcal Y^k
\;\textup{s.t.}\;\phi_2(\boldsymbol y)=i}
F_{\boldsymbol y}
\nonumber\\
&=\big\{f(\boldsymbol x,\boldsymbol y):~
(\boldsymbol x,\boldsymbol y)\in\mathcal S_{XY}^{\,k}
~\textup{s.t.}~\phi_2(\boldsymbol y)=i\big\}
\nonumber\\
&=\big\{\psi\big(\phi_1(\boldsymbol x,\boldsymbol y),i\big):~
(\boldsymbol x,\boldsymbol y)\in\mathcal S_{XY}^{\,k}
~\textup{s.t.}~\phi_2(\boldsymbol y)=i\big\}
\label{eq:chi-admissibility}\\
&\subseteq\big\{\psi(\beta,i):~
\beta\in\Im\,\phi_1\big\},
\label{eq:chi-image-inclusion}
\end{align}
where   the equality
\eqref{eq:chi-admissibility} follows from the
admissibility of the code $\mbC$
(cf.~\eqref{eq:admissibility}).
It thus follows from~\eqref{eq:chi-image-inclusion} that
\begin{align}
\bigg|\bigcup_{\boldsymbol A\in\boldsymbol{\mathcal P}_i}
\boldsymbol A\;\bigg|
\leq|\Im\,\phi_1|=\chi_m^{(k)},
\qquad\forall~1\leq i\leq m.
\label{eq:chi-induced-image-bound}
\end{align}

With the above $m$-covering
$(\boldsymbol{\mathcal P}_1,\boldsymbol{\mathcal P}_2,
\cdots,\boldsymbol{\mathcal P}_m)$
of $\mathcal F^{\otimes k}$, we construct a partition
of $\mathcal F^{\otimes k}$ as follows.
For each $1\leq i\leq m$, we let
\begin{align}
\boldsymbol{\mathcal Q}_i\triangleq
\boldsymbol{\mathcal P}_i\setminus
\bigg(\bigcup_{j=1}^{i-1}\boldsymbol{\mathcal P}_j\bigg).
\label{eq:chi-Q-definition}
\end{align}
By \eqref{eq:chi-Q-definition}, we readily see that
$\boldsymbol{\mathcal Q}_i\cap
\boldsymbol{\mathcal Q}_j=\emptyset$
for all $1\leq i<j\leq m$, and
\begin{align*}
\bigcup_{i=1}^m\boldsymbol{\mathcal Q}_i
=\bigcup_{i=1}^m\boldsymbol{\mathcal P}_i
=\mathcal F^{\otimes k},
\end{align*}
where the last equality follows from
\eqref{eq:chi-induced-covering}.
Thus, $(\boldsymbol{\mathcal Q}_1,
\boldsymbol{\mathcal Q}_2,\cdots,
\boldsymbol{\mathcal Q}_m)$ is a partition of
$\mathcal F^{\otimes k}$.
By the definition of $N_m(\mathcal F^{\otimes k})$
(cf.~\eqref{eq:optimal-partition}), we have
\begin{align}
N_m(\mathcal F^{\otimes k})
&\leq\max_{1\leq i\leq m}
\bigg|\bigcup_{\boldsymbol A\in\boldsymbol{\mathcal Q}_i}
\boldsymbol A\;\bigg|
 \leq\max_{1\leq i\leq m}
\bigg|\bigcup_{\boldsymbol A\in\boldsymbol{\mathcal P}_i}
\boldsymbol A\;\bigg|
 \leq\chi_m^{(k)},
\label{eq:chi-partition-lower-bound}
\end{align}
where the second inequality follows from the fact that
$\boldsymbol{\mathcal Q}_i\subseteq
\boldsymbol{\mathcal P}_i$ for all $1\leq i\leq m$
(cf.~\eqref{eq:chi-Q-definition}),
and the last inequality follows from
\eqref{eq:chi-induced-image-bound}.
 
We next prove that
$\chi_m^{(k)}\leq N_m(\mathcal F^{\otimes k})$.
Toward this end, by the definition of
$N_m(\mathcal F^{\otimes k})$
(cf.~\eqref{eq:optimal-partition}), we let
$(\boldsymbol{\mathcal P}_1,
\boldsymbol{\mathcal P}_2,\cdots,
\boldsymbol{\mathcal P}_m)$ be a partition of
$\mathcal F^{\otimes k}$ such that
\begin{align}
N_m(\mathcal F^{\otimes k})
=\max_{1\leq i\leq m}
\bigg|\bigcup_{\boldsymbol A\in\boldsymbol{\mathcal P}_i}
\boldsymbol A\;\bigg|.
\label{eq:chi-optimal-partition}
\end{align}
For each $1\leq i\leq m$, we let
\begin{align}
\boldsymbol{\mathcal L}_i\triangleq
\big\{\boldsymbol y\in\mathcal Y^k:~
F_{\boldsymbol y}\in\boldsymbol{\mathcal P}_i\big\}.
\label{eq:chi-L-definition}
\end{align}
We readily see that
$(\boldsymbol{\mathcal L}_1,
\boldsymbol{\mathcal L}_2,\cdots,
\boldsymbol{\mathcal L}_m)$
is a partition of $\mathcal Y^k$, and
\begin{align}
\bigcup_{\boldsymbol y\in\boldsymbol{\mathcal L}_i}
F_{\boldsymbol y}
=\bigcup_{\boldsymbol A\in\boldsymbol{\mathcal P}_i}
\boldsymbol A,
\qquad\forall~1\leq i\leq m.
\label{eq:chi-L-image}
\end{align}
It thus follows from \eqref{eq:chi-optimal-partition}
and \eqref{eq:chi-L-image} that
\begin{align*}
\max_{1\leq i\leq m}
\bigg|\bigcup_{\boldsymbol y\in\boldsymbol{\mathcal L}_i}
F_{\boldsymbol y}\;\bigg|
=N_m(\mathcal F^{\otimes k}). 
\end{align*}
Since $m\leq|\mathcal Y|^k$, by further partitioning
some of the nonempty sets if necessary, we may assume
that $\boldsymbol{\mathcal L}_i\ne\emptyset$ for all
$1\leq i\leq m$, and
\begin{align}
\max_{1\leq i\leq m}
\bigg|\bigcup_{\boldsymbol y\in\boldsymbol{\mathcal L}_i}
F_{\boldsymbol y}\;\bigg|
\leq N_m(\mathcal F^{\otimes k}).
\label{eq:chi-L-bound}
\end{align}

With the above partition
$(\boldsymbol{\mathcal L}_1,\boldsymbol{\mathcal L}_2,
\cdots,\boldsymbol{\mathcal L}_m)$
of $\mathcal Y^k$, we construct a $k$-shot code
$\mbC=\{\phi_1,\phi_2;~\psi\}$ for the model
$(X,Y;f)$ as follows.
For each $1\leq i\leq m$, we let
\begin{align}
g_i:~\bigcup_{\boldsymbol y\in\boldsymbol{\mathcal L}_i}
F_{\boldsymbol y}\to\bigg\{1,~2,~\cdots,~
\bigg|\bigcup_{\boldsymbol y\in\boldsymbol{\mathcal L}_i}
F_{\boldsymbol y}\bigg|\bigg\}\label{def-g}
\end{align}
  be a bijection.

\begin{itemize}
\item The two encoding functions $\phi_1$ and $\phi_2$
are defined as follows: for each $1\leq i\leq m$,
\begin{align}
\begin{cases}
\phi_1(\boldsymbol x,\boldsymbol y)
=g_i\big(f(\boldsymbol x,\boldsymbol y)\big) 
&\quad\forall~(\boldsymbol x,\boldsymbol y)
\in\mathcal S_{XY}^{\,k}
~\textup{with}~
\boldsymbol y\in\boldsymbol{\mathcal L}_i;\\[1mm]
\phi_2(\boldsymbol y)=i 
&\quad\forall~\boldsymbol y\in\boldsymbol{\mathcal L}_i.
\end{cases}
\label{eq:chi-encoding-functions}
\end{align}

\item The decoding function
\begin{align*}
\psi:~\Im\,\phi_1\times\Im\,\phi_2
\to(\Im\,f)^k
\end{align*}
is defined by\footnote{For the remaining pairs in the
domain of $\psi$, we define the values of $\psi$
arbitrarily.}
\begin{align}
\psi\big(\phi_1(\boldsymbol x,\boldsymbol y),
\,\phi_2(\boldsymbol y)\big)
=g_{\phi_2(\boldsymbol y)}^{-1}\big(\phi_1(\boldsymbol x,\boldsymbol y)\big).\label{eq:chi-decoding-function}
\end{align} 
\end{itemize}

We first prove the admissibility of the above
$k$-shot code $\mbC$.
Consider an arbitrary source message pair
$(\boldsymbol x,\boldsymbol y)\in\mathcal S_{XY}^{\,k}$.
Since $(\boldsymbol{\mathcal L}_1,
\boldsymbol{\mathcal L}_2,\cdots,
\boldsymbol{\mathcal L}_m)$ is a partition of
$\mathcal Y^k$, there exists a unique integer $i$
with $1\leq i\leq m$ such that
$\boldsymbol y\in\boldsymbol{\mathcal L}_i$, which implies $\phi_2(\boldsymbol y)=i $.
Together with \eqref{eq:chi-encoding-functions} and
\eqref{eq:chi-decoding-function}, we have
\begin{align*}
\psi\big(\phi_1(\boldsymbol x,\boldsymbol y),
\phi_2(\boldsymbol y)\big)
&=g_{i}^{-1}\big(\phi_1(\boldsymbol x,\boldsymbol y)\big) =g_i^{-1}\big(g_i(f(\boldsymbol x,\boldsymbol y))\big)=f(\boldsymbol x,\boldsymbol y),
\end{align*}
which implies the admissibility of the code $\mbC$.

We next consider $|\Im\,\phi_1|$ and $|\Im\,\phi_2|$
of the  code $\mbC$.
By \eqref{eq:chi-encoding-functions}, we readily see that
$
\Im\,\phi_1\subseteq\bigcup_{i=1}^m\Im\,g_i.$
It thus follows that
\begin{align}
|\Im\,\phi_1|
&\leq\bigg|\bigcup_{i=1}^m\Im\,g_i\bigg|
=\max_{1\leq i\leq m}|\Im\,g_i|
\nonumber\\
&=\max_{1\leq i\leq m}
\bigg|\bigcup_{\boldsymbol y\in\boldsymbol{\mathcal L}_i}
F_{\boldsymbol y}\;\bigg|
\leq N_m(\mathcal F^{\otimes k}),
\label{eq:chi-first-image-bound}
\end{align}
where the first and second equalities follow from
the definition of $g_i$ for each $1\leq i\leq m$ (cf.~\eqref{def-g}),
and the last inequality follows from
\eqref{eq:chi-L-bound}.
Furthermore, since $\boldsymbol{\mathcal L}_i\ne\emptyset$
for all $1\leq i\leq m$, by
\eqref{eq:chi-encoding-functions}, we have
\begin{align}
|\Im\,\phi_2|=m.
\label{eq:chi-second-image}
\end{align}

With the above discussion, by the definition of
$\chi_m^{(k)}$ (cf.~\eqref{eq:definition-chi-m}),
we obtain from \eqref{eq:chi-first-image-bound}
and \eqref{eq:chi-second-image} that
\begin{align}
\chi_m^{(k)}\leq|\Im\,\phi_1|
\leq N_m(\mathcal F^{\otimes k}).
\label{eq:chi-partition-upper-bound}
\end{align}
Combining \eqref{eq:chi-partition-lower-bound} and
\eqref{eq:chi-partition-upper-bound}, we have
completed the proof.
\end{IEEEproof}

\subsection{A Single-Letter Characterization of the Rate Region}
\label{sec:rate-region-characterization}

With Theorems~\ref{thm:partition-number-bounds}
and  \ref{lem:chi-partition}, we are ready to
characterize the rate region $\mathcal R(X,Y;f)$
as stated in the following theorem.

\begin{theorem}\label{thm:rate-region}
Consider the model $(X,Y;f)$ of asymmetric zero-error distributed
function compression. Then,
\begin{align}
\mathcal R(X,Y;f)=
\Big\{(R_1,R_2)\in\mathbb R_{\geq0}^2:~
\alpha R_1+R_2\geq\log\Gamma_\alpha(\mathcal F)
~\textup{for all}~\alpha\geq1\Big\}.
\label{eq:main-region}
\end{align}
\end{theorem}

\begin{IEEEproof}
We first prove that
\begin{align}
\mathcal R(X,Y;f)\subseteq
\Big\{(R_1,R_2)\in\mathbb R_{\geq0}^2:~
\alpha R_1+R_2\geq\log\Gamma_\alpha(\mathcal F)
~\textup{for all}~\alpha\geq1\Big\}.
\label{eq:out}
\end{align}
Consider an arbitrary positive integer $k$ and an arbitrary
admissible $k$-shot code
$\mbC=\{\phi_1,\phi_2;~\psi\}$ for the model $(X,Y;f)$.
Let $m=|\Im\,\phi_2|$, where
$1\leq m\leq|\mathcal Y|^k$.
By Theorems~\ref{lem:chi-partition} and
\ref{thm:partition-number-bounds}, we have 
\begin{align}
|\Im\,\phi_1|
\geq\chi_m^{(k)}
=N_m(\mathcal F^{\otimes k}) 
 \geq\sup_{\alpha\geq1}
\bigg(\frac{\big(\Gamma_\alpha(\mathcal F)\big)^k}{m}
\bigg)^{1/\alpha}
 =\sup_{\alpha\geq1}
\bigg(\frac{\big(\Gamma_\alpha(\mathcal F)\big)^k}
{|\Im\,\phi_2|}\bigg)^{1/\alpha},
\label{eq:converse-image-bound}
\end{align}
where the first inequality follows from the definition
of $\chi_m^{(k)}$ (cf.~\eqref{eq:definition-chi-m}).
This immediately implies that
\begin{align*}
\alpha\log|\Im\,\phi_1|+\log|\Im\,\phi_2|
\geq k\log\Gamma_\alpha(\mathcal F),
\qquad\forall~\alpha\geq1.
\end{align*}
By \eqref{def:compr-pair-R_1-R_2}, we thus obtain that
\begin{align}
\alpha R_1(\mbC)+R_2(\mbC)
\geq\log\Gamma_\alpha(\mathcal F),
\qquad\forall~\alpha\geq1.
\label{eq:converse-code-rate}
\end{align}
We note that the inequality \eqref{eq:converse-code-rate}
is true for each positive integer $k$ and each admissible
$k$-shot code $\mbC$ for the model $(X,Y;f)$.
This immediately implies \eqref{eq:out}.

Next, we prove that
\begin{align}
\mathcal R(X,Y;f)\supseteq
\Big\{(R_1,R_2)\in\mathbb R_{\geq0}^2:~
\alpha R_1+R_2\geq\log\Gamma_\alpha(\mathcal F)
~\textup{for all}~\alpha\geq1\Big\}.
\label{eq:in}
\end{align}
Consider an arbitrary pair $(R_1,R_2)$ of nonnegative
real numbers such that
\begin{align}
\alpha R_1+R_2\geq\log\Gamma_\alpha(\mathcal F),
\qquad\forall~\alpha\geq1.
\label{eq:achievability-rate-condition}
\end{align}
For any positive integer $k$, we let
\begin{align}
t=\big\lceil2^{kR_2}\big\rceil
\quad\textup{ and }\quad
m=\min\big\{t,|\mathcal Y|^k\big\}.
\label{eq:achievability-m}
\end{align}
We claim that
\begin{align}
N_m(\mathcal F^{\otimes k})
=N_t(\mathcal F^{\otimes k}).
\label{eq:achievability-partition-number}
\end{align}
To be specific, if $t\leq|\mathcal Y|^k$, then $m=t$,
and hence \eqref{eq:achievability-partition-number}
holds.
On the other hand, if $t>|\mathcal Y|^k$, then
$m=|\mathcal Y|^k$ (cf.~\eqref{eq:achievability-m}). Since $|\mathcal F|\leq|\mathcal Y|$,
we have $t>m\geq|\mathcal F|^k$.
Thus, by \eqref{spec-case-Nt}, we have
\begin{align*}
N_m(\mathcal F^{\otimes k})
=\max_{\boldsymbol A\in\mathcal F^{\otimes k}}
|\boldsymbol A|
=N_t(\mathcal F^{\otimes k}).
\end{align*}

By Theorems~\ref{lem:chi-partition} and
\ref{thm:partition-number-bounds}, we have
\begin{align}
\chi_m^{(k)}
&=N_m(\mathcal F^{\otimes k})
=N_t(\mathcal F^{\otimes k}) \leq\epsilon_k\cdot
\sup_{\alpha\geq1}
\bigg(\frac{\big(\Gamma_\alpha(\mathcal F)\big)^k}{t}
\bigg)^{1/\alpha},
\label{eq:achievability-chi-bound1}
\end{align}
where the second equality   follows from
\eqref{eq:achievability-partition-number}, and
$\epsilon_k$ is a positive real number depending only
on $\mathcal F$ and $k$ with
$\lim_{k\rightarrow+\infty}\epsilon_k^{1/k}=1$.
Further, for each $\alpha\geq1$, we have
\begin{align}
\bigg(\frac{\big(\Gamma_\alpha(\mathcal F)\big)^k}{t}
\bigg)^{1/\alpha}
&\leq
\bigg(\frac{\big(\Gamma_\alpha(\mathcal F)\big)^k}
{2^{kR_2}}\bigg)^{1/\alpha} \leq
\bigg(\frac{2^{k(\alpha R_1+R_2)}}{2^{kR_2}}
\bigg)^{1/\alpha}
=2^{kR_1},
\label{eq:achievability-sup-bound}
\end{align}
where the first inequality follows from
\eqref{eq:achievability-m}, and the second inequality
follows from \eqref{eq:achievability-rate-condition}.
Since \eqref{eq:achievability-sup-bound} holds for all
$\alpha\geq1$, by \eqref{eq:achievability-chi-bound1},
we obtain that
\begin{align}
\chi_m^{(k)}\leq\epsilon_k\cdot2^{kR_1}.
\label{eq:achievability-chi-bound}
\end{align}

By the definition of $\chi_m^{(k)}$
(cf.~\eqref{eq:definition-chi-m}), there exists an
admissible $k$-shot code
$\mbC=\{\phi_1,\phi_2;~\psi\}$ for the model $(X,Y;f)$
such that
$|\Im\,\phi_1|=\chi_m^{(k)}$ and $|\Im\,\phi_2|=m$.
For this code $\mbC$, by \eqref{eq:achievability-chi-bound},
we have
\begin{align}
R_1(\mbC)
=\frac{\log|\Im\,\phi_1|}{k}
=\frac{\log\chi_m^{(k)}}{k}
\leq R_1+\frac{\log\epsilon_k}{k}.
\label{eq:achievability-rate-1}
\end{align}
Further, we have
\begin{align}
R_2(\mbC)
&=\frac{\log|\Im\,\phi_2|}{k}
=\frac{\log m}{k}
\nonumber\\
&\leq\frac{\log t}{k} 
=\frac{1}{k}\log\big\lceil2^{kR_2}\big\rceil
\leq R_2+\frac{1}{k},
\label{eq:achievability-rate-2}
\end{align}
where the first inequality follows from $m\leq t$
by~\eqref{eq:achievability-m}; the last equality
follows from
$t=\big\lceil2^{kR_2}\big\rceil$ by~\eqref{eq:achievability-m}; and the last
inequality follows from the fact that
$\lceil2^{kR_2}\rceil\leq2\cdot2^{kR_2}$.
Since $\lim_{k\rightarrow+\infty}\epsilon_k^{1/k}=1$,
we have
\begin{align*}
\lim_{k\rightarrow+\infty}\frac{\log\epsilon_k}{k}
=\lim_{k\rightarrow+\infty}\log\epsilon_k^{1/k}=0.
\end{align*}
It thus follows from \eqref{eq:achievability-rate-1}
and \eqref{eq:achievability-rate-2} that  
$(R_1,R_2)$ is achievable.
This proves \eqref{eq:in}.

Combining \eqref{eq:out} and \eqref{eq:in}, we have
completed the proof.
\end{IEEEproof}

\end{document}